\documentclass[fleqn,usenatbib,useAMS]{mnras}

\usepackage{graphicx}	
\usepackage{amsmath}	
\usepackage{amssymb}	
\usepackage{multicol}        
\usepackage{bm}		
\usepackage{pdflscape}	
\usepackage{array}
\usepackage{url}

\newcommand{\lpt}[1]{%
    \ifnum#1=0715
        {GPM~J071507$-$114153}%
    \else\ifnum#1=0750
        {ASKAP~J075024$-$205945}%
    \else\ifnum#1=0704
        {GLEAM-X~J0704$-$37}%
    \else\ifnum#1=1101
        {ILT~J1101+5521}%
    \else\ifnum#1=1839
        {GPM~J1839$-$10}%
    \else\ifnum#1=1832
        {ASKAP~J1832$-$0911}%
    \else\ifnum#1=1745
        {GCRT~J1745$-$3009}%
    \else\ifnum#1=1627
        {GLEAM-X~J162759.5$-$523504.3}%
    \else\ifnum#1=174508
        {ASKAP~J174508.9$-$505149}%
    \else\ifnum#1=0630
        {CHIME~J0630$+$25}%
    \else\ifnum#1=1448
        {ASKAP J144834$-$685644}%
    \else\ifnum#1=1634
        {CHIME~J1634$+$44}%
    \else\ifnum#1=1935
        {ASKAP~J193505.1$+$214841.0}%
    \else\ifnum#1=18395
        {ASKAP~J183950.5$-$075635.0}%
    \else\ifnum#1=1755
        {ASKAP~J175534.9$-$252749.1}%
    \else\ifnum#1=1651
        {ASKAP~J165130.3$-$45052}%
    \else\ifnum#1=1700
        {ASKAP~J170036.6$-$445758}%
    \else\ifnum#1=1424
        {ASKAP J142431.2$-$612611}%
    \else\ifnum#1=1555
        {LPT J155543.7$-$563102}%
    \fi\fi\fi\fi\fi\fi\fi\fi\fi\fi\fi\fi\fi\fi\fi\fi\fi\fi\fi
}

\newcommand{\hyman}{1}
\newcommand{\kaplan}{2}
\newcommand{\spreeuw}{3}
\newcommand{\hwa}{4}
\newcommand{\lyman}{5}
\newcommand{\hwb}{6}
\newcommand{\horvath}{7}
\newcommand{\pelisoli}{8}
\newcommand{\caleb}{9}
\newcommand{\hwc}{10}
\newcommand{\rodriguez}{11}
\newcommand{\ruiter}{12}
\newcommand{\donga}{13}
\newcommand{\wangz}{14}
\newcommand{\lee}{15}
\newcommand{\dongb}{16}
\newcommand{\bloot}{17}
\newcommand{\anumara}{18}
\newcommand{\mo}{19}
\newcommand{\dobie}{20}
\newcommand{\mcsweeneya}{21}
\newcommand{\pritchard}{22}
\newcommand{\wangt}{23}
\newcommand{\anumarb}{24}
\newcommand{\rose}{25}
\newcommand{\knigge}{26}
\newcommand{\hymanb}{27}
\newcommand{\mcsweeneyb}{28}

\usepackage[T1]{fontenc}
\usepackage{ae,aecompl}

\usepackage{newtxtext,newtxmath}

\title[Are LPTs WD binaries?]{Could all long-period radio transients be white dwarf binaries?}

\author[Pelisoli et al.]{
Ingrid Pelisoli$^{1}$\thanks{E-mail: ingrid.pelisoli@warwick.ac.uk} \&
Natasha Hurley-Walker$^{2}$\thanks{E-mail: nhw@icrar.org}
\\
$^{1}$Department of Physics, University of Warwick, Gibbet Hill Road, Coventry, CV4 7AL, UK\\
$^{2}$International Centre for Radio Astronomy Research, Curtin University, Kent St, Bentley WA 6102, Australia
}
\date{Last updated XXX; in original form XX}

\pubyear{2026}

\begin{document}
\label{firstpage}
\pagerange{\pageref{firstpage}--\pageref{lastpage}}
\maketitle

\begin{abstract}
Long-period radio transients (LPTs) are a phenomenon characterised by radio pulses displaying periods in the range of minutes to hours or even days, too long to be explained as rotationally-powered neutron stars. Their nature is an ongoing dilemma, with slow spinning magnetars and binary white dwarf stars emerging as the leading scenarios. Recent optical confirmation that some LPTs are white dwarf binaries, combined with the growing number of sources pointing at an abundant type of system as their origin, favour the latter scenario. To investigate the feasibility of explaining all known LPTs as white dwarf binaries, we compare their observed periods with theoretical expectations for close white dwarf binaries, compare their X-ray fluxes to known populations, and test whether their optical and near-infrared magnitudes are consistent with hosting a white dwarf binary. We find that the observed periods of LPTs are generally compatible with near Roche lobe filling companions to white dwarfs, and in particular all systems where the companion is detected are consistent with a filling factor $>70$\%. The X-ray fluxes match the range for populations of white dwarf binaries, and optical magnitudes cannot rule out a white dwarf given the high reddening experienced by most LPTs. Near-infrared limits generally rule out early-type companions, but are consistent with the late-type companions that would be Roche-lobe filling at the observed periods. We propose a white dwarf binary framework that can explain all 19 published LPTs except \lpt{0750}, assuming its tentative 14.5 day period is real and orbital.
\end{abstract}

\begin{keywords}
 white dwarfs -- radio continuum: transients -- novae, cataclysmic variables -- stars: magnetars
\end{keywords}


\section{Introduction}


Radio emission from stars is indicative of particle acceleration in the presence of a magnetic field. The most common example are neutron star pulsars, but with recent developments in radio astronomy resulting in surveys with larger fields-of-view and better angular resolution, and with improved interrogation of the data, a wider range of radio phenomena are being identified. This has led to some puzzling discoveries, such as long-period radio transients (LPTs): sources showing pulsed radio emission with periods ranging from minutes to hours  whose origin is unknown. These sources typically show strong polarisation and varying activity windows, but have no unifying properties other than the (relatively) long periods \citep[see][for a review]{Rea2026}.

The first LPT discovery is retrospectively thought to be \lpt{1745}, an intermittent radio source with a period of 77~min in the direction of the Galactic Centre \citep{Hyman2005}. The dispersion measure, and hence the distance, to this source were poorly constrained, as were its coordinates, therefore no confident optical/infrared counterpart was ever found \citep{Kaplan2008}. After a long hiatus, the next discovery was \lpt{1627} \citep{Hurley-Walker2022}. Similarly to \lpt{1745}, this source is not always active in radio, its position is not well constrained, and searches for an optical/infrared counterpart have been unsuccessful \citep{Lyman2025}. This discovery paved the way to many others that followed, with 19~LPTs published to date (see Table~\ref{tab:lpts}).


The nature of the progenitor(s) of LPTs remains an open question. Two main scenarios have been put forward to explain their origin: slow-spinning magnetars, or binary white dwarf systems. In normal magnetars, as for tradiational pulsars, radio emission is explained as being rotation-powered, but it becomes intermittent because of the strong magnetic field \citep[e.g.][]{Rea2012}. The long periods of LPTs would be a challenge to this model and likely require a different powering mechanism, such as magnetic field decay \citep[e.g.][]{Cooper2024}. Even more problematic is the large number of sources known, which would imply a very high formation rate of slow magnetars that cannot be reproduced by any evolutionary scenario \citep{Rea2024}. Binary white dwarf systems have thus emerged as a promising alternative scenario, given their higher space density compared to neutron stars. In this type of system, the companion can act as a source of charged particles that emit non-thermally when accelerated due to magnetic interaction between the two stars, though the exact details of the mechanism are uncertain \citep[e.g.][]{Yang2026}. Although isolated white dwarfs have also been proposed as a possible underlying source, there is no evidence that they can sustain magnetic fields high enough to trigger pair production \citep{Rea2024, Wang2Takata026}, and searches for radio emission from isolated white dwarfs were unsuccessful \citep{Pelisoli2024}.

On the other hand, radio emission has been detected from a number of white dwarf binaries, in particular from cataclysmic variables (CVs), where the white dwarf accretes from a cool companion \citep{Coppejans2015, Coppejans2016, Ridder2023}. More than a third of the white dwarfs in CVs are magnetic \citep{Pala2020}, which combined with mass transfer from a companion provides conditions for radio emission. Additionally, CVs show periods in the same range as observed for LPTs: their orbital periods range from $\approx 80$~min (a period minimum at which the companion becomes degenerate and the orbital period increases as a result of mass transfer) to a few hours \citep{Knigge2011} and they host white dwarfs that can be spun-up by accretion, displaying periods of a few minutes. As well as CVs, some non-accreting white dwarf binaries have also been found to show radio emission, notably the so-called binary white dwarf pulsars AR~Scorpii \citep[AR Sco,][]{Marsh2016} and eRASSU~J191213.9‒441044 \citep[J1912-4410,][]{Pelisoli2023, Schwope2023}. These systems show pulsed radio emission on both the spin period of the white dwarf, of the order of minutes, and the orbital period of the system, of the order of hours, again matching the periods of LPTs. 


Supporting the white dwarf binary scenario, four LPTs have confirmed optical counterparts that are white dwarf systems. \lpt{1101} \citep{deRuiter2025} and \lpt{0704} \citep{Hurley-Walker2024, Rodriguez2025} are both white dwarfs with cool main sequence companions showing radio emission coincident with the orbital period of the binary, of 2.1 and 2.9~hours, respectively. Both host relatively cool white dwarfs ($T_\mathrm{eff} \lesssim 8000$~K) and are proposed to be pre-CVs, where the companion is not currently filling its Roche lobe but mass transfer is predicted to start in $\sim$1\,Gyr \citep{Rodriguez2026}. A third source, \lpt{174508} also harbours a white dwarf with a cool companion \citep{Rose2026} and has been proposed to be a period-bouncer CV \citep{Knigge2026}: a system that has evolved beyond the orbital period minimum, towards longer periods, after the companion lost enough mass to become substellar. Finally, \lpt{1448} \citep{Anumarlapudi2025} was recently confirmed as a CV by \citet{Mo2026}. The nature of the companion is not well constrained by existing observations, but the system could also be a period bouncer.


The existence of systems such as \lpt{174508}, where a magnetic white dwarf has a substellar companion in a binary old enough to have evolved beyond a period bounce, was explained by \citet{Schreiber2023} as a natural consequence of the evolution of white dwarfs in CVs. As white dwarfs age and cool down, they often become magnetic. The mechanism behind the late emergence of the magnetic field is not well understood \citep[][and references therein]{Castro-Tapia2026}, but the increase of magnetism with age is observed even in the isolated population of white dwarfs \citep{Bagnulo2021}. This evolutionary model also explains the existence of binary white dwarf pulsars: if the magnetic field emerges earlier, when the white dwarf is still spinning faster than its orbit due to accretion of mass and angular momentum, magnetic interaction with the companion facilitates the transfer of angular momentum from the white dwarf spin to the orbit, causing the system to temporarily detach. Binary white dwarf pulsars are thus thought to be a short-lived phase in the evolution of CVs \citep{Schreiber2021}. With time, the spin progressively synchronises with the orbit and mass transfer can start again, though now regulated by the magnetic field. Similarly to white dwarf pulsars, LPTs could be the radio counterparts of white dwarf binaries at different stages of white dwarf binary evolution, with their range of periods reflecting different stages in the angular momentum evolution of these binaries.

Considering this existing evolutionary framework that can potentially explain the nature of LPTs, in this work we investigate the feasibility of a white dwarf binary being the underlying source in all currently known LPTs taking into account orbital configuration constraints and the properties of individual objects.








\section{Theoretical constraints on orbital period}
\label{sec:theory}

The formation model for white dwarf pulsars of \citet{Schreiber2021} requires a phase of accretion-induced spin up, followed by a detached phase triggered by the emergence of the white dwarf magnetic field. When isolated, white dwarfs have rotations of periods of the order of days \citep[e.g.][]{Hermes2017} due to the large amount of angular momentum lost during stellar evolution. Fast rotation requires either a merger \citep[e.g.][]{Kilic2021}, or mass accretion. The latter does not necessarily require a main sequence companion: depending on the initial orbital separation, mass transfer could commence only after the companion radius increases due to nuclear evolution, as is the case for CVs with orbital periods longer than 7--8~h \citep{Smith1998}. Therefore, \citet{Schreiber2021}'s model can be generalised for evolved companions.

A consequence of this model is that the companions in white dwarf pulsar binaries are expected to be close to filling their Roche lobes \citep[as has been directly determined for AR~Sco, which has a filling factor $>80$\%,][]{Pelisoli2022}, given that they have recently donated mass to the white dwarf. This would not necessarily need to be the case for systems that show no sign of a spun-up white dwarf and are potentially pre-CVs, i.e. have not undergone mass transfer yet, as could be the case for \lpt{0704} and \lpt{1101}, given the low white dwarf temperatures suggesting no compressional heating from accretion has occurred \citep{CastroSegura2025}. However, for there to be non-thermal emission as observed, the binary is still expected to have a relatively small separation. That is because emission models require the magnetic field of the white dwarf to be at least comparable to the companion's magnetic field at the emission region \citep[e.g.][]{Yang2026}. Assuming a dipolar field, the white dwarf field at a distance $r$ from the white dwarf, $B_r = B_\mathrm{WD}(R_\mathrm{WD}/r)^3$ (where $B_\mathrm{WD}$ is the surface field of the white dwarf and $R_\mathrm{WD}$ its radius), must therefore be $B_r \gtrsim B_\mathrm{comp}$, where $B_\mathrm{comp}$ is the field of the companion. For fields in the range observed for magnetic white dwarfs ($10^6-10^8$~G) and non-compact stars ($10-10^3$~G), this would imply separations $\lesssim 10^{7/3}~R_\mathrm{WD}$, i.e. $\lesssim 2~R_{\odot}$. Additionally, the companion is a natural source of charged particles (through for example its wind) that can be accelerated to generate non-thermal emission, and this feeding mechanism is more efficient in close orbits.

For the majority of known LPTs, the only known potentially binary property is the period. In many cases, it is not clear whether the observed period is orbital, spin, or a beat between the two. For some systems, an interpretation as spin or beat is favoured, due to the detection of interpulses with distinct polarisation behaviour, indicating emission from two poles \citep{Lee2025,2026arXiv260934102H}. For close binaries, in particular for (near) Roche lobe filling systems, an orbital period alone can provide information on which types of companions can be close to filling their Roche lobe. Combining Kepler's third law,
\begin{equation}
    a^3 = \frac{G(m_\mathrm{WD} + m_\mathrm{comp} )}{4\pi^2}P_\mathrm{orb}^2,
\end{equation}
where $a$ is the orbital separation, $m_\mathrm{WD}$ is the white dwarf mass, $m_\mathrm{comp}$ is the companion mass, and $P_\mathrm{orb}$ is the orbital period, with Eggleton's Roche lobe approximation \citep{Eggleton1983}:
\begin{equation}
    R_\mathrm{RL}^{\mathrm{comp}} \approx \frac{0.49q^{2/3}}{0.6q^{2/3} + \ln(1+q^{1/3})}a \approx \frac{0.44224q^{0.33}}{(1+q)^{0.2}}a
\end{equation}
where the mass ratio $q$ is given by $m_\mathrm{comp}/m_\mathrm{WD}$, the orbital period becomes a function of only the stellar masses and of the companion radius:
\begin{equation}
    P_\mathrm{orb} \approx 0.35\left(\frac{R_\mathrm{comp}}{R_{\odot}}\right)^{3/2}\left(\frac{m_\mathrm{comp}}{M_{\odot}}\right)^{-1/2}\left(\frac{2}{q+1}\right)^{0.2} \mathrm{days}.
\end{equation}

\begin{figure*}
	\includegraphics[width=0.5\textwidth]{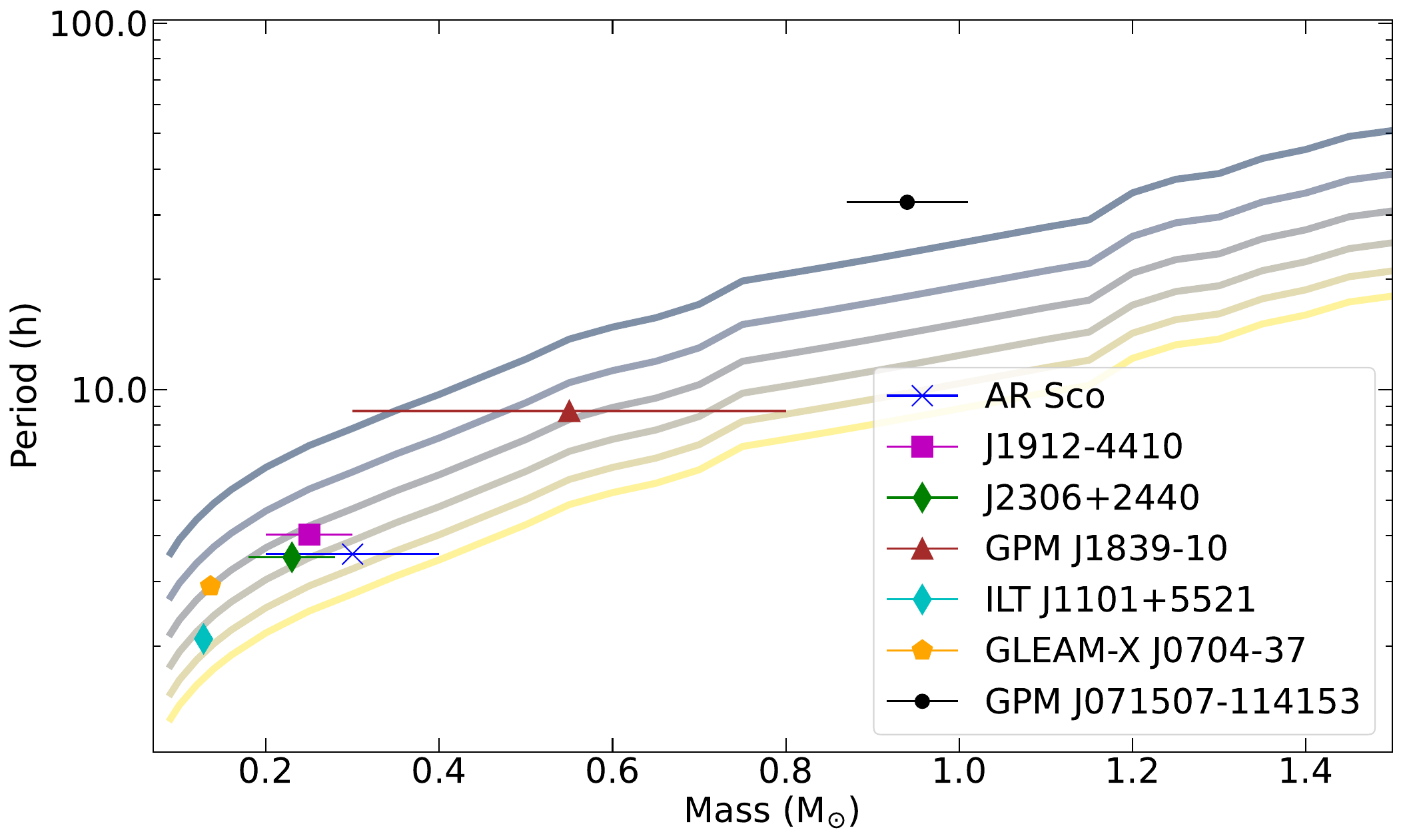}
    \includegraphics[width=0.48\textwidth]{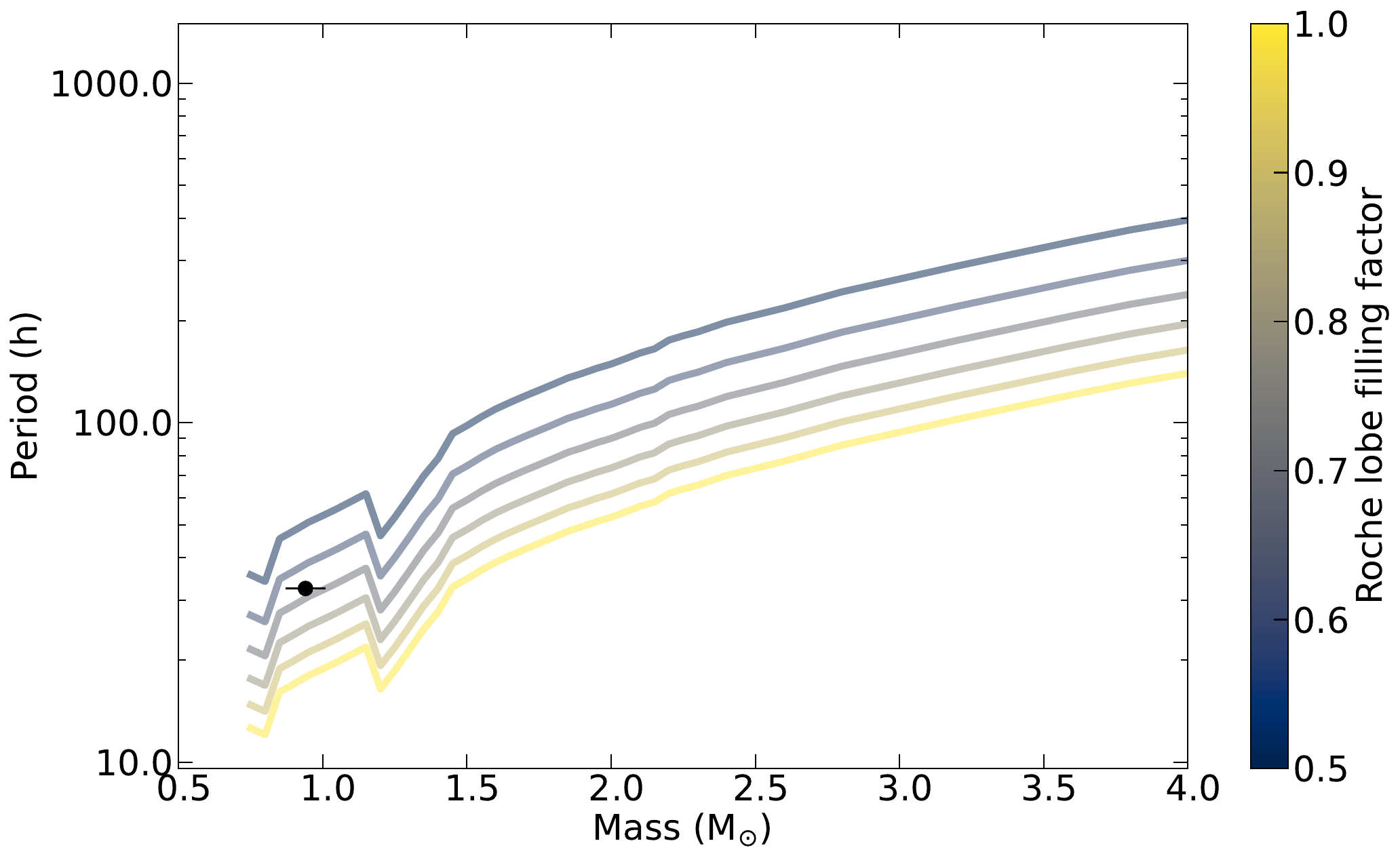}
    \caption{Orbital period as a function of companion mass, with the lines indicating their expected relationship for different Roche lobe filling factors (0.5, 0.6, 0.7, 0.8, 0.9 and 1.0, as indicated by the colourbar), assuming a canonical white dwarf mass of 0.6~M$_{\odot}$. The left panel shows the relationship for main sequence stars, whereas the right shows it for a subgiant star. Systems where both the (tentative) orbital period and the companion mass are known are shown by the different symbols as indicated. As well as known LPTs, we also show the three known binary white dwarf pulsars for comparison \citep[AR~Sco, J1912-4410, and SDSS~J230641.47$+$244055.8,][]{CastroSegura2025}. \lpt{174508} and \lpt{1448} are not displayed as the companions are known to be overfilling their Roche lobe \citep{Rose2026, Knigge2026, Mo2026}. In the main sequence scenario, all known systems are consistent with the companion having a filling factor of at least 0.7, with the exception of \lpt{0715}, which would only have such a filling factor in the subgiant scenario.}
    \label{fig:rlof_mass}
\end{figure*}

With this in consideration, we used evolutionary tracks from the PAdova and TRieste Stellar Evolution Code (PARSEC) calculated by \citet{Bressan2012} to calculate the period at which stars in the main sequence, subgiant, or giant branch (see Appendix~\ref{extra:defs} for details on how these were defined) are (close to) Roche lobe filling when in a binary system with a typical white dwarf. Figure~\ref{fig:rlof_mass} shows the period as a function of mass for the main sequence and subgiant scenarios, which are sufficient to explain all known systems for which there is an estimate for the companion mass, which are indicated in the figures. For most systems, a main sequence companion would have a Roche lobe filling factor of at least 70 per cent given the observed mass and orbital periods. The only exception is \lpt{0715} \citep{McSweeney2026}, for which only a subgiant companion would be Roche lobe filling, given its long orbital period.

\begin{figure*}
	\includegraphics[width=0.9\textwidth]{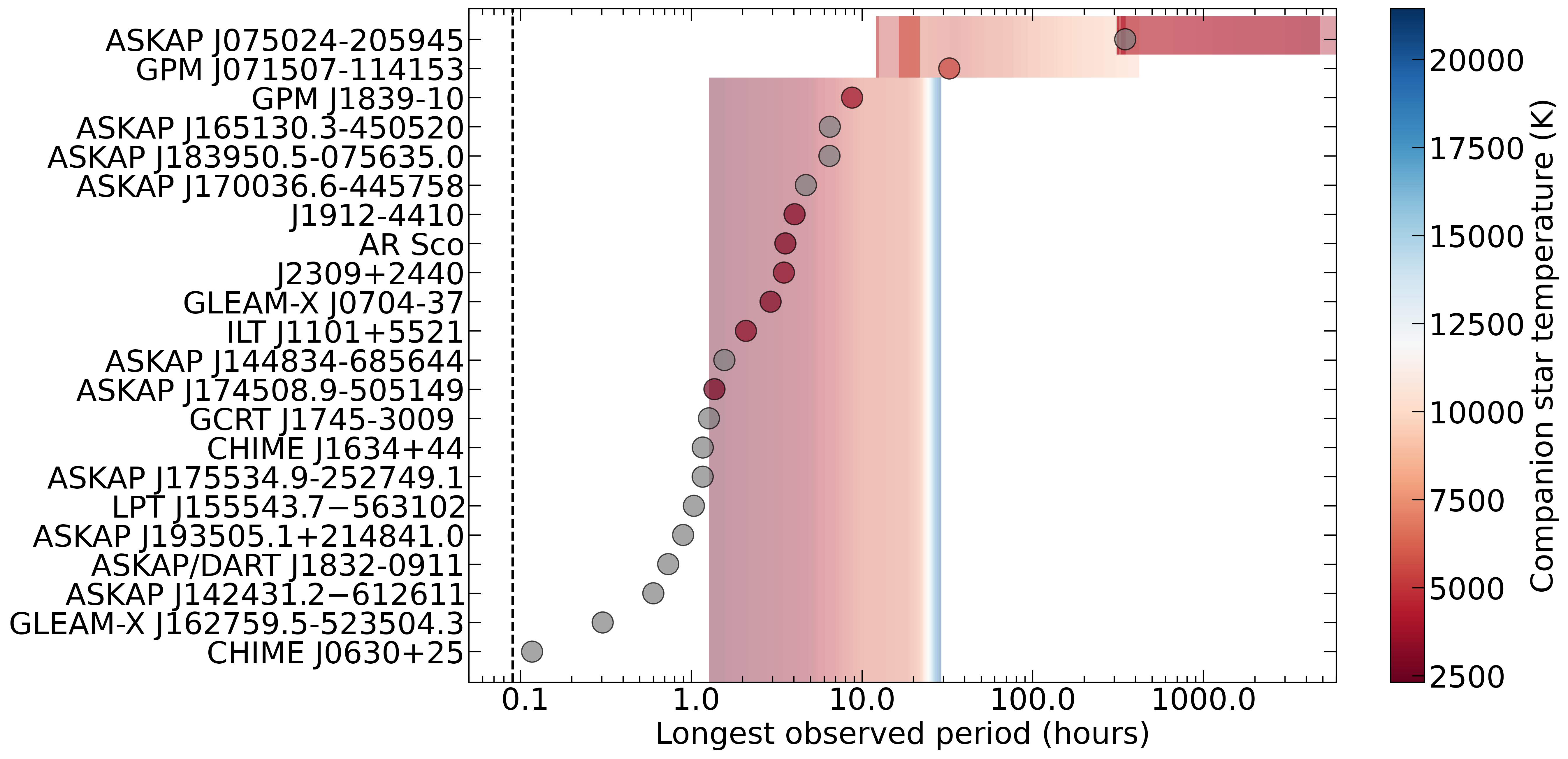}
    \caption{The known LPTs plotted according to their longest observed radio period, in descending order from top to bottom. The shaded areas show the period at which a main sequence, subgiant or giant star (from left to right) would be filling its Roche lobe for the temperature shown in the colourbar. For subgiants and giants, the relationship between mass, radius and temperature is not monotonic (like it is for main sequence stars), which leads to some overlap shown by the darker colours. The symbols for known LPTs are coloured by temperature as well, if known, or grey otherwise. A large fraction of LPTs show periods consistent with a near-Roche-lobe-filling main sequence star, \lpt{0715} is consistent with a subgiant companion (also considering its temperature), and \lpt{0750} could have either a subgiant or giant companion. A number of systems have periods that are too short for normal companions, but are still consistent with AM~CVn-type binaries, with none showing periods shorter than the tightest known AM~CVn binary \citep[HM~Cnc, whose 5.4~min period, first determined by][is shown by the dashed vertical line]{Israel2002}. Alternatively, for some of these systems the observed period could be the spin, with an as-of-yet undetected longer orbital period.}
    \label{fig:rlof_period}
\end{figure*}

Figure~\ref{fig:rlof_period} shows all known LPTs, including those without an identified counterpart enabling mass/temperature estimate, sorted by their longest observed radio period. The majority of systems show periods consistent with a late-type main sequence companion star that is close to filling its Roche lobe. As mentioned above, \lpt{0715} is a notable exception, as the companion would only be near Roche lobe filling if it is a subgiant. \lpt{0750} \citep{Anumarlapudi2026} is also consistent with the subgiant scenario, if it has a sufficiently hot companion ($T_\mathrm{eff} \gtrsim 7,000$~K), whereas a cool companion would only be consistent with a Roche lobe filling giant (in Section~\ref{sec:obs}, both of these scenarios are ruled out by the observed magnitude limits). Some systems have observed periods that are too short to accommodate a main sequence star companion in the white dwarf binary scenario, where the orbital period minimum is $\approx 80$~min \citep[though this value is predicted to decrease by almost a factor of two for very low metallicities,][]{Kalomeni2016}. Still, they all have periods that are longer than the shortest known white dwarf binary system \citep[HM~Cnc, with a 5.4~min period,][]{Israel2002}. Therefore, if the observed period is the orbit, they could still be explained as AM~CVn binaries where the companion is either a white dwarf or a stripped helium star \citep[as suggested for \lpt{1832} by][]{Horvath2026b}. Notably, the AM~CVn HM~Cnc is a candidate transient radio source \citep{Ramsay2007, Sahu2026}. The observed period being the spin rather than the orbit remains a possibility for some of these systems, in which case there could be a longer orbital period consistent with a normal star companion \citep[as was found to be the case for \lpt{1839},][]{Horvath2026a}.

\section{Observational constraints}
\label{sec:obs}

Table~\ref{tab:lpts} lists existing observational constraints on optical/near-infrared (NIR) and X-ray emission for known LPTs. Thirteen out of the nineteen known LPTs have an optical/NIR constraint, seven of which are actual detections (two of those, \lpt{1839} and \lpt{1634}, have non-negligible chance alignment probabilities) and six are only upper limits on magnitude. The detections include the four confirmed (i.e. there is a direct detection of the orbital period through radial velocities) white dwarf-main sequence binaries \lpt{0704}, \lpt{1101}, \lpt{174508} and \lpt{1448}, the candidate white dwarf binaries \lpt{1839} and \lpt{0715}, and \lpt{1634}, which has been suggested to be a white dwarf binary by \citet{Bloot2025}, whereas \citet{Dong2025b} argued for a neutron star system. In X-rays, only three out of the seventeen known systems have been detected (\lpt{174508}, \lpt{1448}, and \lpt{1832}), with a further thirteen systems having upper limits in flux or luminosity.

\begin{figure*}
	\includegraphics[width=0.7\textwidth]{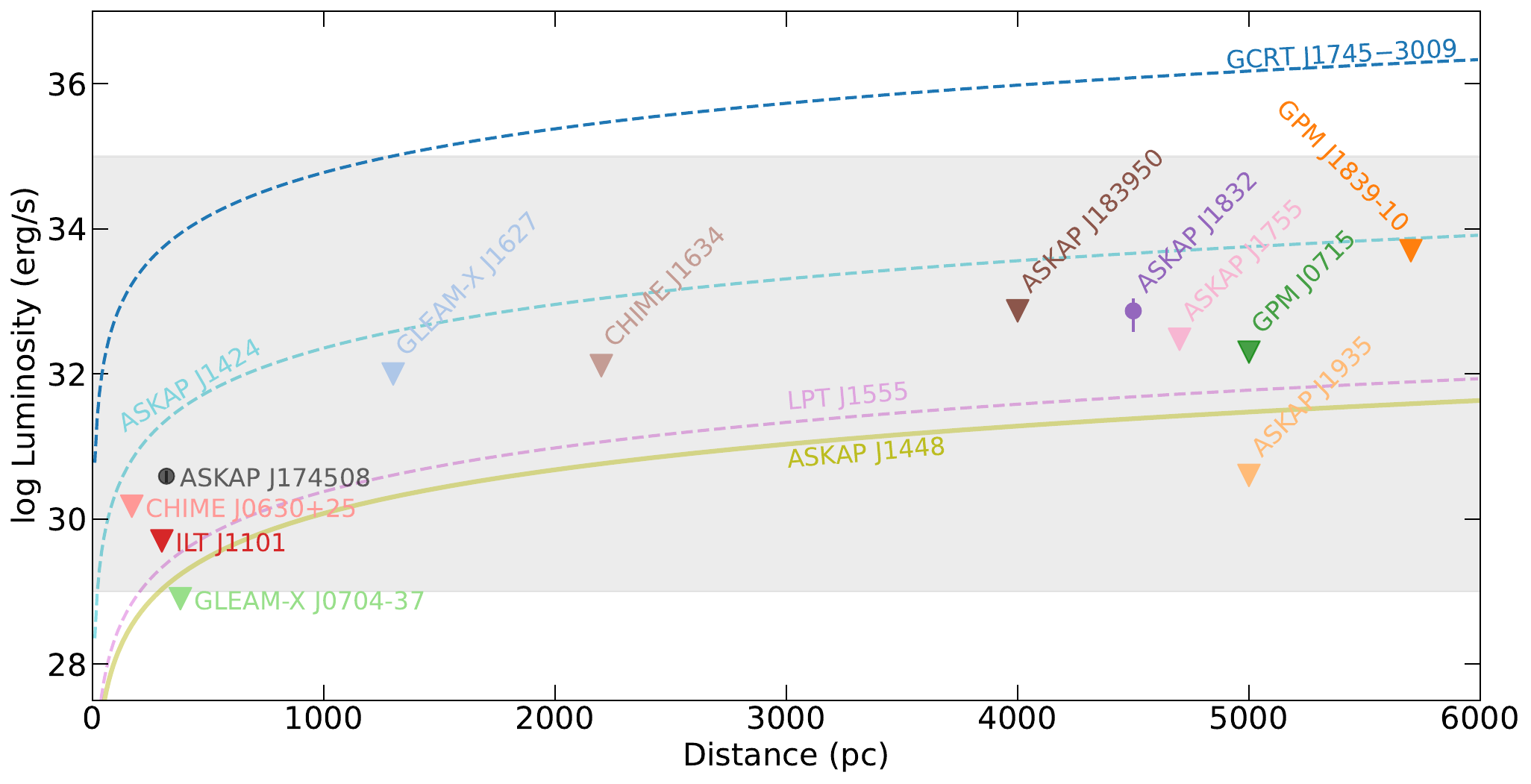}
    \caption{X-ray luminosity as a function of distance for the known LPTs, as labelled in the figure (some names have been truncated). Upper limits are represented as inverted triangles, and detections as circles with errorbars (the errorbar for \lpt{174508} is smaller than the symbol size). The upper limits for \lpt{1745}, \lpt{1424}, and \lpt{1555} are shown by dashed lines, and the flux detection for \lpt{1448} is shown by a solid line (in these cases the distance is unconstrained). The shaded region shows the range of X-ray luminosities observed for interacting white dwarf binaries (see details in text).}
    \label{fig:xrays}
\end{figure*}

Figure~\ref{fig:xrays} shows the X-ray luminosity as a function of distance for systems with known constraints, compared to the range of fluxes expected from white dwarf binaries known or proposed to emit in radio. For non-accreting white dwarf pulsars, the typical X-ray luminosity is $\sim 10^{30}$~erg~s$^{-1}$ \citep{Marsh2016, Schwope2023}, whereas for accreting white dwarf systems the luminosity can reach $10^{35}$~erg~s$^{-1}$, with typical values around $10^{30-31}$~erg~s$^{-1}$ for CVs and $10^{29-31}$~erg~s$^{-1}$ for AM~CVns \citep{Suleimanov2022, Rodriguez2025a}. Observed limits for known LPTs are consistent with these scenario in all cases. The only system to have an upper limit slightly below typical values for white dwarf binaries is \lpt{0704}, which is already confirmed as a white dwarf binary.

To investigate existing optical constraints, we calculated expected apparent $g$ and $K_s$ magnitudes as a function of distance and temperature for a white dwarf and a main sequence star, respectively. These bands were chosen because they are the blue and NIR bands that have the most known constraints, and because the white dwarf is expected to dominate in the $g$-band (unless the companion is of early type, a scenario that does not fit any known LPT, as shown in Fig.~\ref{fig:rlof_period}), whereas a cool main sequence star dominates in the $K_s$ band, which facilitates a general view as we can treat each star separately. For white dwarfs, we used the models of \citet{Koester2010}, with fixed surface gravity at $\log~g = 8$ \citep[the mean and mode value for white dwarfs, e.g.][]{OBrien2024} and fixed radius at $0.01$~R$_{\odot}$. For main sequence stars, we used solar-metallicity NextGen models \citep{Hauschildt1999} with $\log g = 5$ and with radii interpolated from \citet{Bressan2012} for each temperature. Reddening was included as a function of distance using the 3D reddening maps of \citet{Lallement2018}, $R_V = 3.1$ and the extinction law of \citet{Fitzpatrick2007}. We take reddening values at the median galactic coordinates of known LPTs ($l \approx 230^{\circ}$, $b \approx -3^{\circ}$) to illustrate the expected changes in magnitude. Notes on individual systems considering reddening values in their actual locations are presented in Appendix~\ref{extra:notes}.

Figure~\ref{fig:gmag} shows the resulting white dwarf $g$ magnitude compared to the systems that have a known upper limit or possible detection. In all cases, a white dwarf cannot be excluded considering the distance and the observed magnitude. The most constraining case is \lpt{1634} which would have a relatively cool white dwarf at the median reddening, but when the actual reddening in the direction of the source is considered, we find that the temperature would be 12\,000--27\,000~K, in good agreement with \cite{Bloot2025}. Figure~\ref{fig:Kmag} shows the main sequence $K_s$ magnitude. Early-type companions are ruled out in all cases, as they would have been detected, but late-type main sequence companions ($T_\mathrm{eff} \lesssim 4000$~K) would have been below detection limits for all systems that have a $K_s$ constraint. In a white dwarf binary scenario, this is in good agreement with the observed periods of LPTs, which, if orbital, are only consistent with a close to Roche-lobe filling late-type companion (Fig.~\ref{fig:rlof_period}). This is also in good agreement with the expectation based on the model of \citet{Schreiber2021} that the white dwarf should be old enough for its field to have emerged: if the companion were of early type, it would have evolved beyond the main sequence, whereas late-type companions have longer main sequence lifetimes.

\begin{figure}
	\includegraphics[width=0.975\columnwidth]{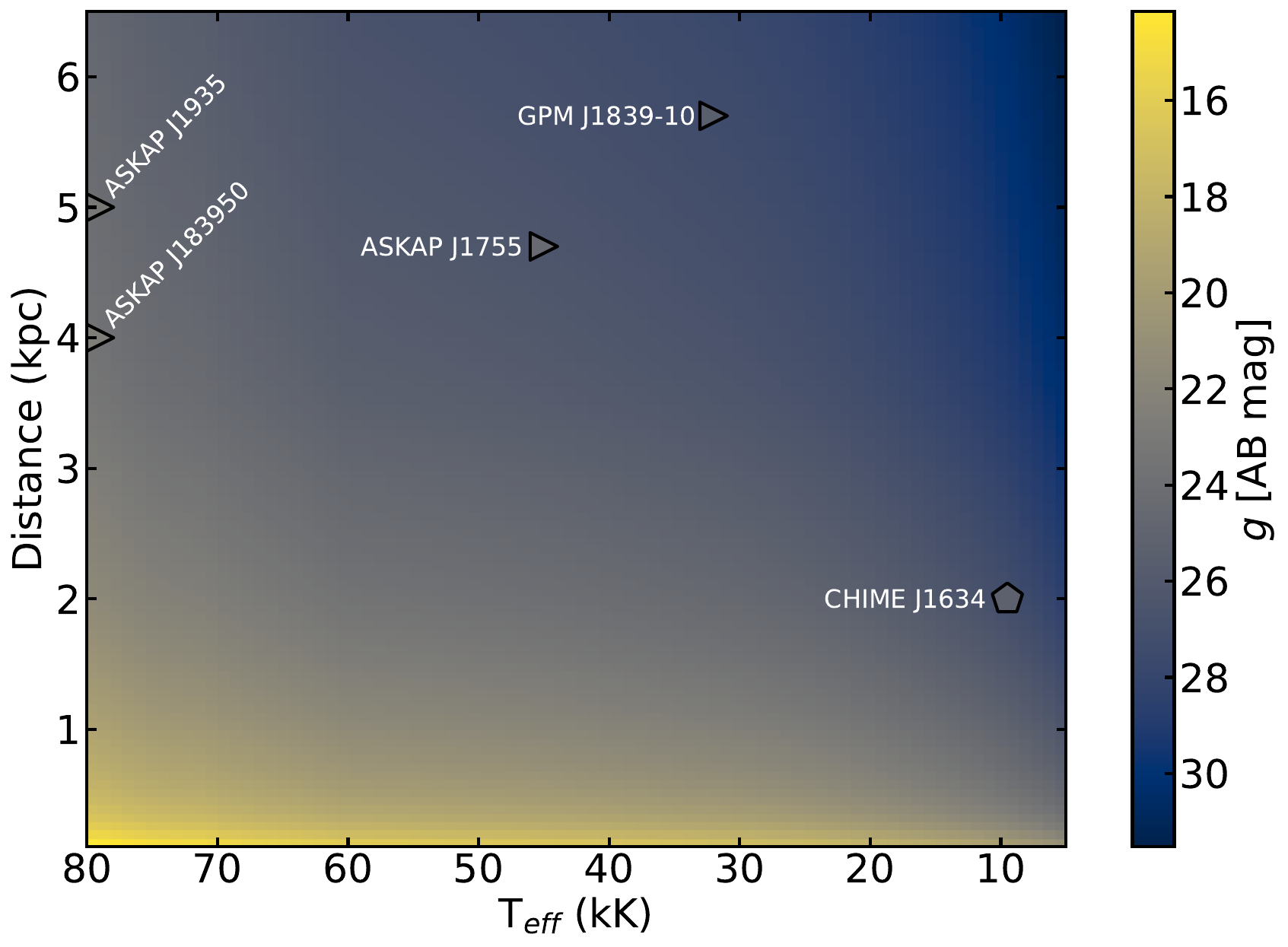}
    \caption{Apparent $g$ magnitude as a function of distance and white dwarf effective temperature, assuming $\log~g = 8$ and radius $0.01$~R$_{\odot}$. Magnitudes were calculated using the SDSS $g$-filter bandpass and hydrogen atmosphere models of \citet{Koester2010}. LPTs with existing constraints are indicated on the plot for the median reddening scenario (see text). Values quoted on the text use the reddening at the LPT coordinates and might thus differ from what is shown in this figure. Triangles indicate upper limits, with the point in the direction of allowed temperatures. \lpt{1634}'s tentative detection is shown as a pentagon. We omit the distance errorbars for readability, given that the magnitude values presented here are in any case not exact due to the assumption of a median reddening.}
    \label{fig:gmag}
\end{figure}

\begin{figure}
	\includegraphics[width=\columnwidth]{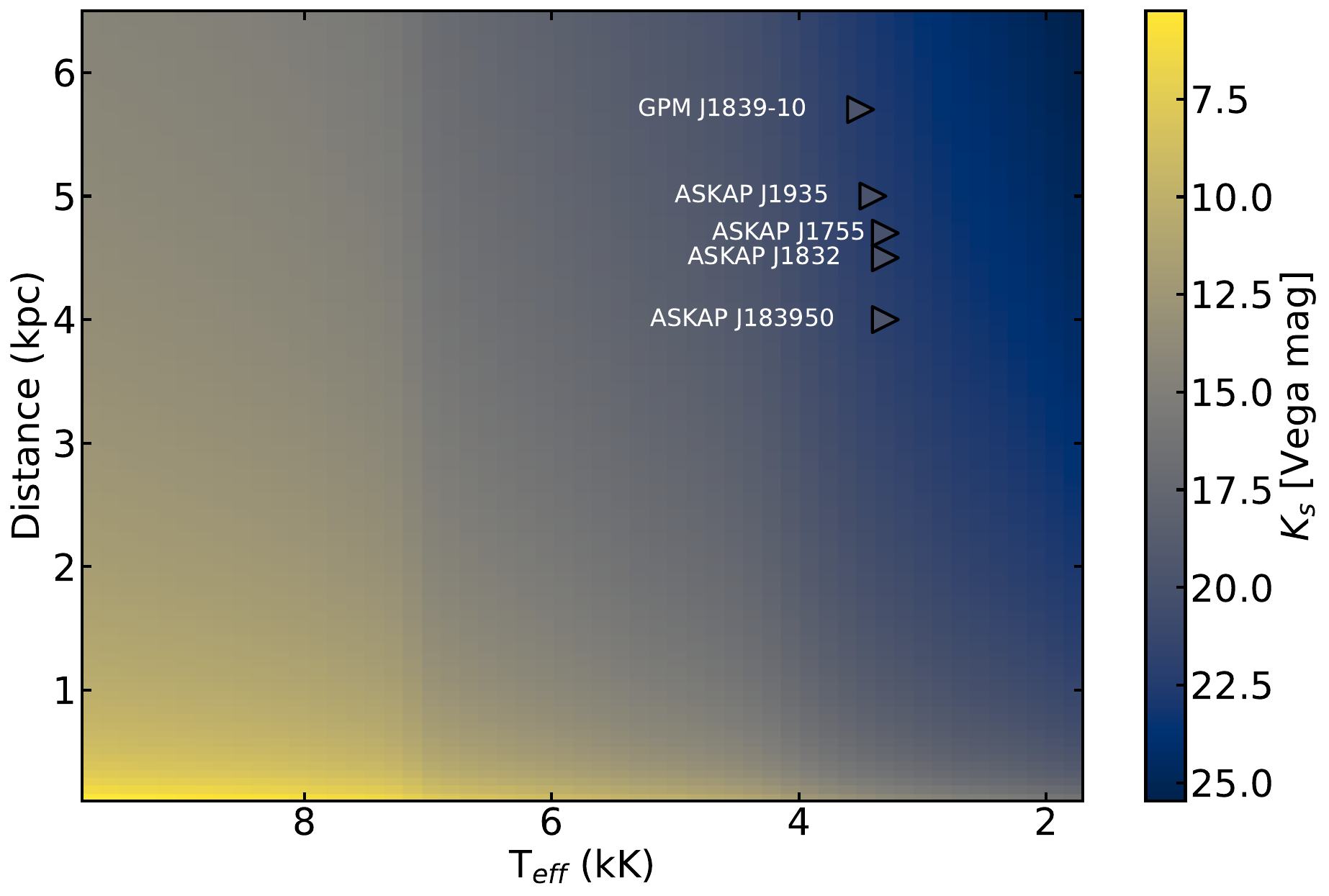}
    \caption{Same as Fig.~\ref{fig:gmag}, but for the $K_s$ magnitude and main sequence star temperatures. The radii are interpolated for each temperature from the previously mentioned models of \citet{Bressan2012} and we used solar-metallicity NextGen models \citep{Hauschildt1999} with $\log g = 5$.}
    \label{fig:Kmag}
\end{figure}

Two cases deserve additional attention, as their observed radio periods suggested a main sequence companion would not lead to radio emission if in a white dwarf binary, given the wide separation. These are \lpt{0750} and \lpt{0715}, with long periods of 14.5 and 1.3 days, respectively.

\begin{figure*}
	\includegraphics[width=0.49\textwidth]{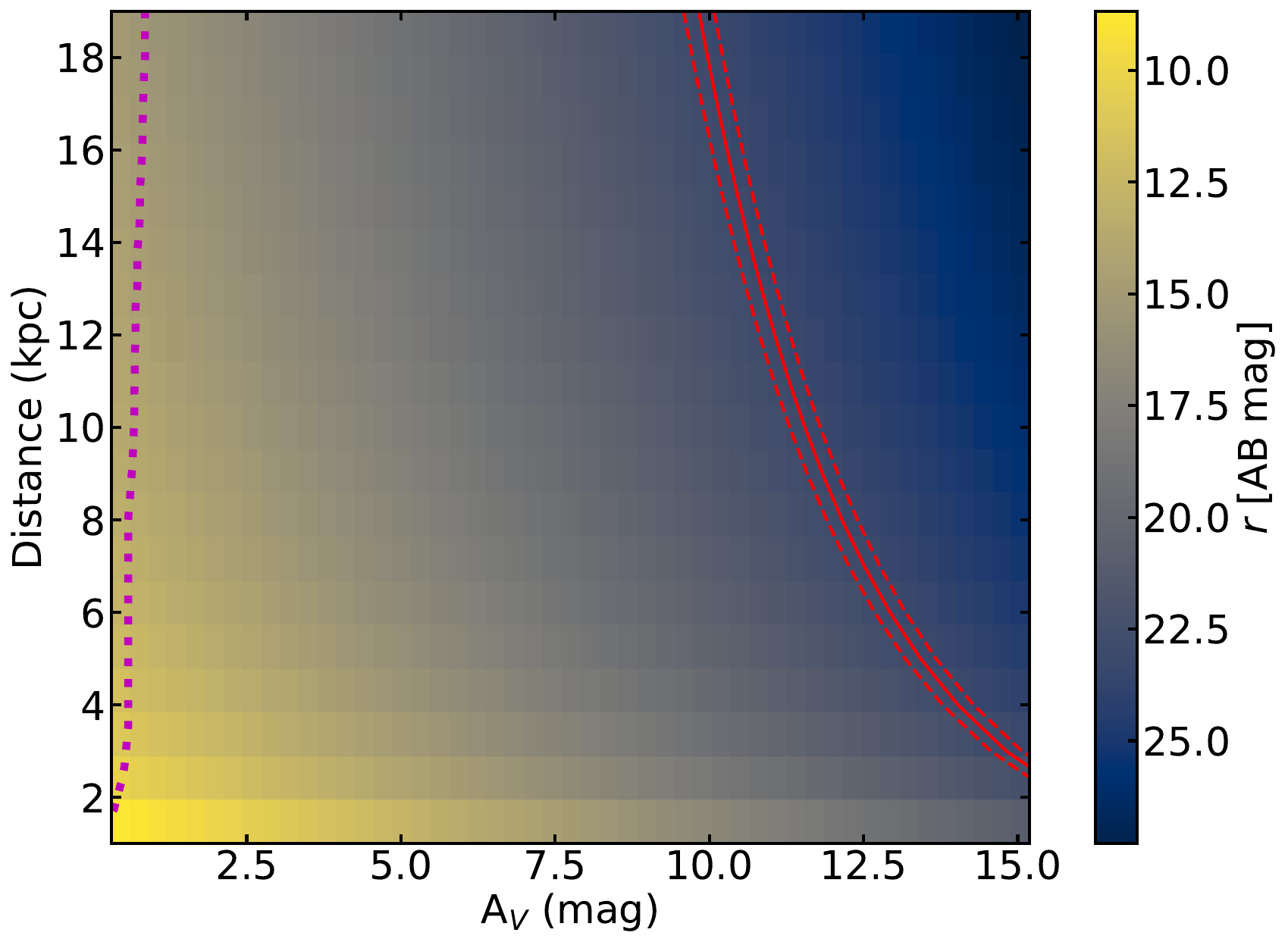}
    \includegraphics[width=0.49\textwidth]{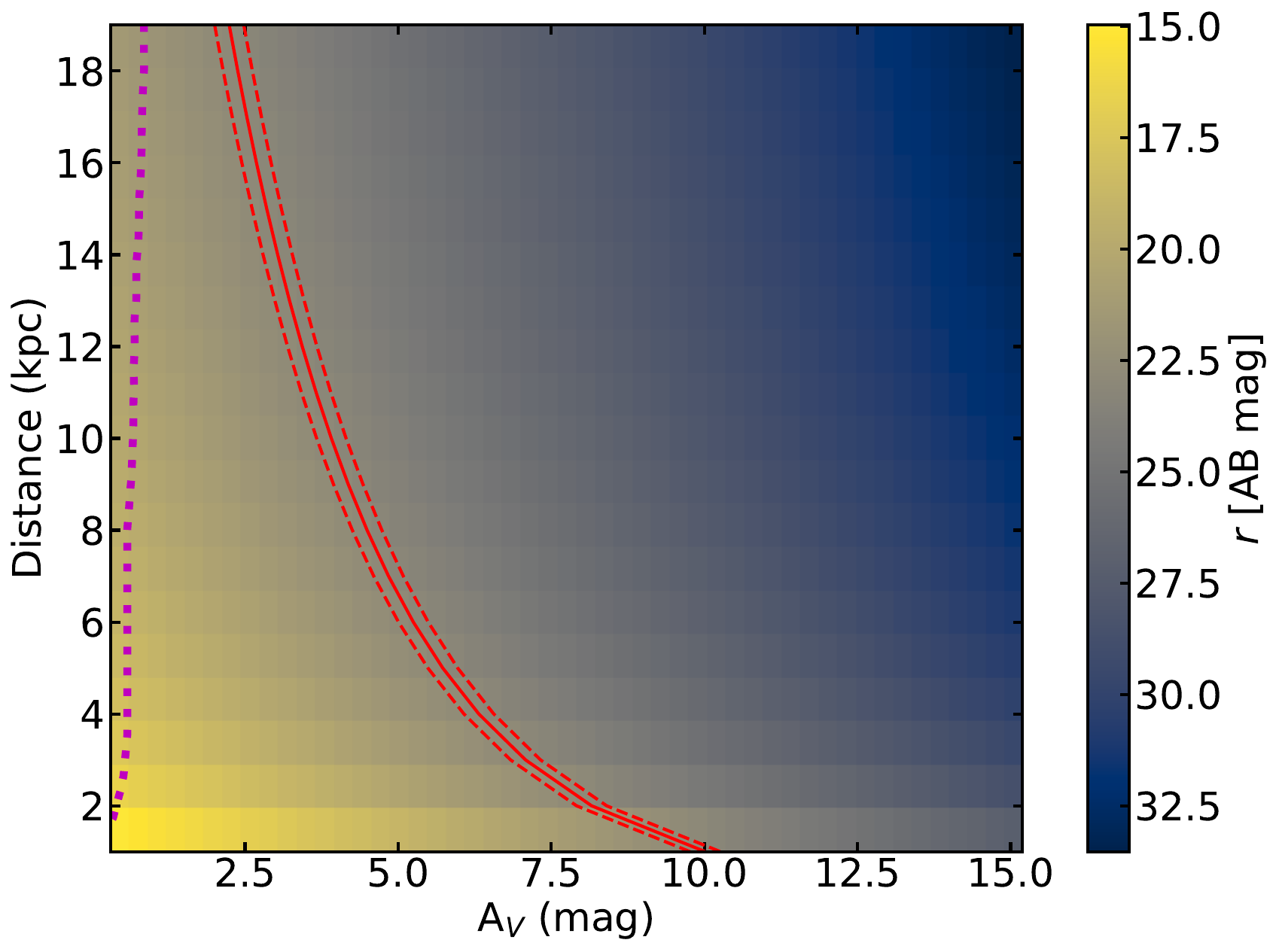}
    \caption{\lpt{0750}'s apparent $r$ magnitude as a function of distance and reddening for a 3.5~M$_{\odot}$ (right) and 0.75~M$_{\odot}$ subgiant companion, with radii and temperature determined from the models of \citet{Bressan2012}. The red solid line shows the magnitude upper limit from \citet{Anumarlapudi2026}, with the dashed lines indicating the $\pm0.2$ uncertainty. Magnitudes brighter than this line, which lie to the left of it, are excluded. The magenta dotted line indicates the expected reddening as a function of distance in the direction of \lpt{0750}, and indicate where the system would be expected to lie for the different combinations of distance and reddening. With this taken into account, a subgiant should have been detected if present.}
    \label{fig:j0750}
\end{figure*}

For \lpt{0750}, the short period is $\approx 1$~h and a white dwarf binary scenario was proposed \citep{Anumarlapudi2026}, but there is no optical/NIR counterpart and the periods themselves are uncertain. \lpt{0750}'s NIR magnitudes are highly contaminated by a foreground bright star, so we use the $r$ magnitude to probe detectability of a subgiant star that could be the companion to a fast-spinning white dwarf. Taking the optimistic scenario of only 50 per cent Roche lobe filling factor (which would imply a companion of $\approx 3.5$~M$_{\odot}$), a subgiant star should have been detected (Fig.~\ref{fig:j0750}, left), unless the reddening is much higher than suggested by models. Even a low-mass subgiant (0.75~M$_{\odot}$) would have been detected given the expected range of reddening values at \lpt{0750}'s direction (Fig.~\ref{fig:j0750}, right).

\begin{figure*}
	\includegraphics[width=0.49\textwidth]{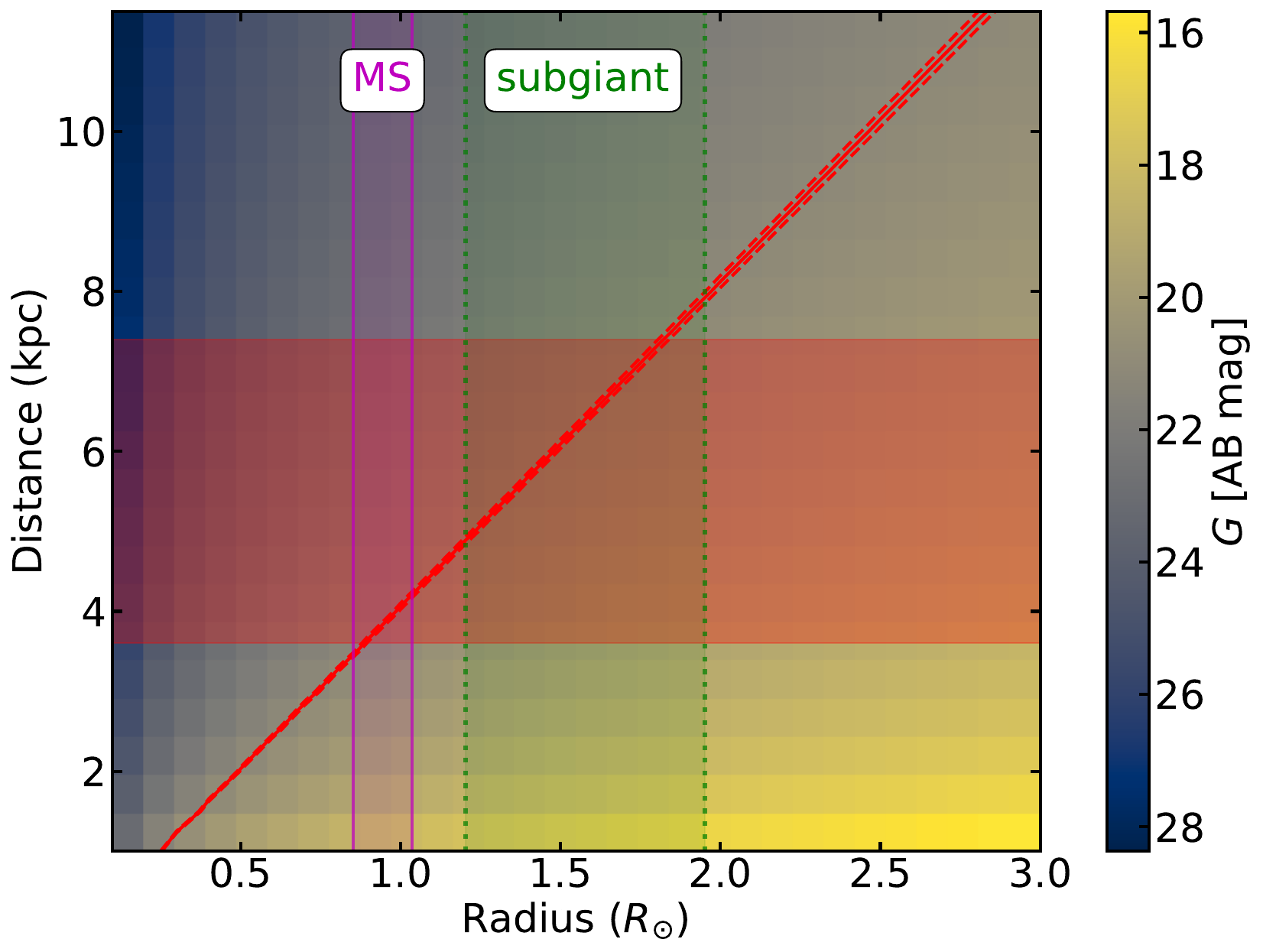}
    \includegraphics[width=0.49\textwidth]{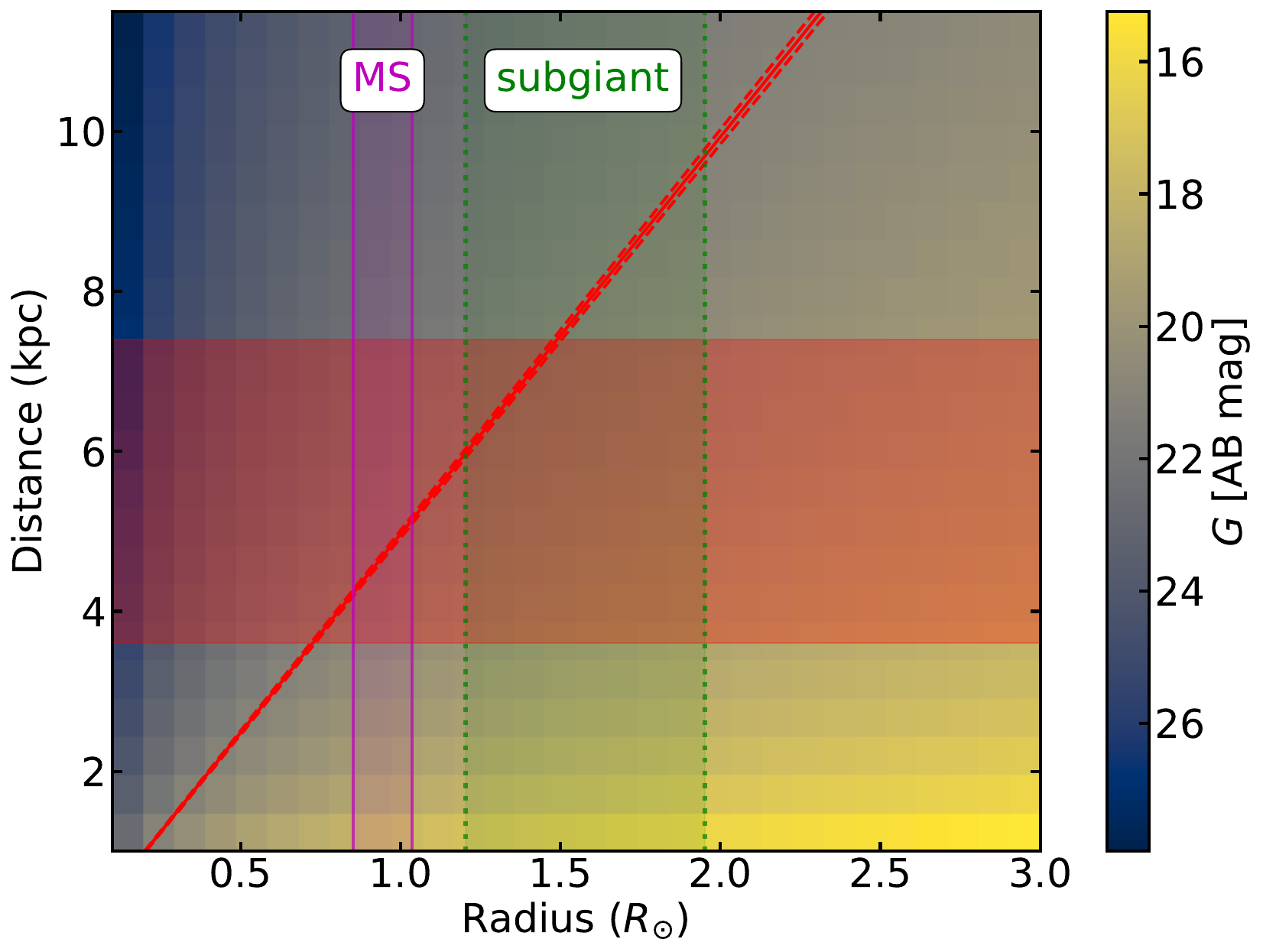}
    \caption{\lpt{0715}'s apparent $G$ magnitude as a function of distance and radius for a temperature of 5200 (left) or 5800~K (right), spanning the range suggested by spectroscopy, and assuming $A_V = 4$ \citep[the best fit value,][]{McSweeney2026}. The red shaded horizontal region represents the range of distances suggested by different electron density models for the measured dispersion measure \citep{McSweeney2026}. The red solid line shows the {\it Gaia} magnitude of 21.11, with the dashed lines indicating the $\pm0.02$ uncertainty -- allowed configurations must have a magnitude that matches this line. The magenta solid lines and shaded area delimit the range of radii spanned by main sequence models for the temperature range of $5200-5800$~K, whereas green dotted lines and shading show the same for subgiant models. Therefore, the observed magnitude is consistent with a main sequence star for distances at the lower edge of the distance range, or with a subgiant for larger distances.}
    \label{fig:j0715}
\end{figure*}

In the case of \lpt{0715}, there is a confirmed optical counterpart found to show a G-type spectrum and a short period of 7.9~min, leading to the interpretation that the system is a white dwarf binary where the short period is the white dwarf spin and the long period is the orbit \citep{McSweeney2026}. We use the precise {\it Gaia} $G$ magnitude of $21.11\pm0.02$ to probe both the main sequence (where the companion would be far from filling its Roche lobe) and the subgiant scenario (which would be favoured in our interpretation that the system needs to be near Roche-lobe filling to trigger radio emission). The distance to the system is poorly constrained from the dispersion measure, given that different Galactic models give very different electron densities, resulting in distances of 3.6 or 7.4~kpc. Spectral fits in \citet{McSweeney2026} constrained the temperature of the detected optical counterpart to be $5200-5800$~K, and the reddening to $A_V = 4.0\pm0.5$. For this range of temperatures, a main sequence star would have radii in the range $\approx0.85-1.0$~R$_{\odot}$, whereas a subgiant would have radii $\approx 1.2- 2.0$~R$_{\odot}$ \citep{Bressan2012}, which, with the large uncertainty in distance, means either scenario could explain the observed magnitude (see Fig.~\ref{fig:j0715}). Notably the maximum $E(B-V)$ in the maps of \citet{Lallement2018} is $\approx 0.65$ for a distance of 4~kpc, which gives $A_V \approx 2$ (assuming $R_V = 3.1$), much smaller than the fitted value of $\approx 4$. This may suggest that distances larger than 4~kpc, and thus the subgiant scenario, is preferred.

\begin{landscape}
\begin{table}
  \centering
  \caption{Known LPTs, in order of discovery, with key properties in the context of this work: longest detected radio period, short period (if detected), distance, UV/optical/IR magnitudes, companion properties, and X-ray flux or luminosity. For additional details, consult the provided references.}
  \label{tab:lpts}
  \begin{tabular}{lccccccc}
  \hline
  \hline
  Identifier & Long period & Short period & Distance & Magnitudes & Companion type & X-ray detection & References \\
   & (min) & (min) &  (pc) & or limits$^{*}$ & or temperature & or limit &  \\

  \hline
  GCRT J1745$-$3009 & 77 & - & unconstrained & unconstrained & unknown & $< 5 \times 10^{-10}$~erg/s/cm$^2$ & \hyman, \kaplan, \spreeuw \\
  \noalign{\smallskip}
  GLEAM-X J162759.5$-$523504.3 & 18 & - & $1300\pm500$ & unconstrained & unknown & $ <1\times10^{32}$~erg/s & \hwa, \lyman \\
  \noalign{\smallskip}
               &     &    &               & $K_s = 19.7^{\dagger}$, $z_s = 22.7$, & & & \\
  GPM J1839-10 & 525 & 21 & $5700\pm2900$ & $i_s  > 23.4$, $r_s > 24.5$,  & mid-K to mid-M & $ < 5\times 10^{33}$~erg/s & \hwb, \horvath, \pelisoli \\
                 &     &    &               & $g_s > 25.5$, $u_s > 24.7$ & & & \\
                 &    &   &             & (chance alignment probability of 7\%) &  &  &  \\

   \noalign{\smallskip}
                           &    &   &               &  $J > 21.4^{\dagger}$, $H > 20.5^{\dagger}$,  & & & \\
  ASKAP J193505.1+214841.0 & 54 & - & $\approx5000$ & $K_s > 19.8^{\dagger}$, $g > 23.3$, $r > 23.2$,  & unknown & $ <4\times10^{30}$~erg/s & \caleb \\
                           &    &   &               &  $i > 23.1$, $z > 22.3$, $y > 21.3$ & & & \\
  \noalign{\smallskip}
  GLEAM-X J0704-37 & 175 & - & $380\pm10$ & $G = 20.8^{\dagger}$ & 3000~K & $<8\times10^{28}$~erg/s & \hwc, \rodriguez \\
  \noalign{\smallskip}
  ILT J1101+5521 & 125 & - & $300\pm30$ & $G = 20^{\dagger}$ & 3000~K & $<5\times10^{29}$~erg/s & \ruiter, \rodriguez \\
  \noalign{\smallskip}
  CHIME J0630+25 & 7 & - & $170^{+310}_{-100}$ & unconstrained & unknown & $<1.5\times10^{30}$~erg/s & \donga \\
  \noalign{\smallskip}
  ASKAP J1832-0911 & 44 & - & $4500\pm1200$ & $K_s > 19.86^{\dagger}$, $J_s > 19.98^{\dagger}$ & unknown & $7.4\pm3.6 \times 10^{32}$~erg/s & \wangz \\
  \noalign{\smallskip}
                           &     &   &               & $J > 19.2^{\dagger}$, $K_s > 19.6^{\dagger}$, &  & & \\
  ASKAP J183950.5-075635.0 & 387 & - & $4000\pm1200$ & $i > 21.8$, $r > 22.9$, $g > 22.7$ & unknown & $<7.4 \times 10^{32}$ erg/s & \lee \\
                           &     &   &               & $g > 22.7$ &  &  & \\
  \noalign{\smallskip}
                 &    &   &             & $J > 24.7$, $r = 25.6$, $g = 25.3$ &	 &  &   \\
  CHIME J1634+44 & 70? & 14 & $1400-3000$ & $u=25.1$, $FUV = 23.8$ & unknown & $<1.3 \times 10^{32}$ ergs/s & \dongb, \bloot \\
                 &    &   &             & (chance alignment probability of 6\%) &  &  &  \\
  \noalign{\smallskip}
  ASKAP J144834-685644 & 94 & - & unconstrained & variable  & unconstrained & $\approx 1 \times 10^{-14}$ erg/s/cm$^2$ & \anumara, \mo \\
                       &    &    &           & (18-22 mag in the optical) & (consistent with 2300~K) &  & \\  
  \noalign{\smallskip}
                           &    & &                &  $K > 18.1$, $H > 19.0$, $J > 19.8$, &  &  &   \\
  ASKAP J175534.9-252749.1 & 70 &-& $\approx 4700$ &  $Y > 21.4$, $z > 22.5$, $r > 24.0$, & unknown & $ < 3 \times 10^{32}$ erg/s &  \dobie, \mcsweeneya \\
                           &  & &  &  $i > 23.3$, $g > 24.5$ &  & &  \\
  \noalign{\smallskip}
                             &    & &                &  $J>22.5$, $K_s>19.5$, $Y>20.8$ &  &  &   \\
  ASKAP J142431.2$-$612611 & 36 & - & unconstrained & $z>21.6$, $i>22.1$, $r>22.6$, & unknown & $<1.9\times10^{-12}$\,erg/s/cm$^{2}$ & \pritchard \\
                             &  & &  &  $g>23.5$, NUV$>21.47$ &  & &  \\
  \noalign{\smallskip}  
  ASKAP J165130.3-450520 & 389 & - & unconstrained & $J > 20.5$ & unknown & unconstrained & \wangt \\
  \noalign{\smallskip}  
  ASKAP J170036.6-445758 & 282 & - & unconstrained & $J > 19.8$ & unknown & unconstrained & \wangt \\
  \noalign{\smallskip}  
  ASKAP J075024-205945 & 20880 & 60 & unconstrained & $r > 23$, $i > 23$, $z > 22.5$ & unknown & unconstrained & \anumarb \\
   &  &  &  & (contaminated by bright neighbour) &  &  & \\
  \noalign{\smallskip}  
   ASKAP J174508.9-505149 & 82 & - & 320 & $G = 19.4^{\dagger}$ & 1800~K & $3.9\pm0.7 \times 10^{30}$~erg/s & \rose, \knigge\\
    \noalign{\smallskip}     
   LPT J155543.7$-$563102 & 62.2 & -- & unconstrained & $y>19.84$, $z>20.12$, $I>20.62$,  & unknown & $< 2 \times 10^{-14}$ erg/s/cm$^{2}$ & \hymanb \\
                                &  & &  &  $r>21.22$, $g>23.00$ &  & &  \\
  \noalign{\smallskip}     
   GPM J071507-114153 & 1948 & 7.9 & 3600-7400 & $G = 21.1^{\dagger}$ & 5500~K & $< 2 \times 10^{32}$ erg/s & \mcsweeneyb \\
  \hline
  \hline
  \end{tabular}
  \begin{minipage}{\columnwidth}
  \hyman\ \citet{Hyman2005}, \kaplan\ \citet{Kaplan2008},  \spreeuw\ \citet{Spreeuw2009},  \hwa\ \citet{Hurley-Walker2022}, \lyman\ \citet{Lyman2025}, \hwb\ \citet{Hurley-Walker2023}, \horvath\ \citet{Horvath2026a}, \pelisoli \citet{Pelisoli2025}, \caleb\ \citet{Caleb2024},  \hwc\ \citet{Hurley-Walker2024}, \rodriguez\ \citet{Rodriguez2026}, \ruiter\ \citet{deRuiter2025}, \donga\ \citet{Dong2025a}, \wangz\ \citet{Wang2025}, \lee\ \citet{Lee2025}, \dongb\ \citet{Dong2025b}, \bloot\ \citet{Bloot2025}, \anumara\ \citet{Anumarlapudi2025}, \mo\ \citet{Mo2026}, \dobie\ \citet{Dobie2024}, \mcsweeneya\ \citet{McSweeney2025},  \pritchard{} \citet{2026PASA...43...83P}, \wangt\ \citet{Wang2026}, \anumarb\ \citet{Anumarlapudi2026}, \rose\ \citet{Rose2026}, \knigge\ \citet{Knigge2026}, \hymanb\ \citet{2026arXiv260934102H}, \mcsweeneyb\ \citet{McSweeney2026}\\
  $^{*}$ AB system, except for those followed by $^{\dagger}$ which are Vega magnitudes.
  \end{minipage}
\end{table}
\end{landscape}

\section{Discussion}

Existing observational constraints for known LPTs, both in X-rays and optical/NIR, do not rule out a white dwarf binary as the underlying source in the vast majority of cases. The only potential exception is \lpt{0750}, whose long period of 14.5 days, if confirmed as orbital, would require an evolved companion for there to have been recent mass transfer onto the white dwarf (expected for its proposed $\approx 1$~hour spin period), yet there is no $r$-band detection even though reported limits are well below the apparent magnitude of evolved stars, considering the reddening in the direction of \lpt{0750}. Still, with the little information known about this system, and about the actual conditions for radio emission from white dwarf binaries, it is not possible to completely rule out a white dwarf binary as the underlying source -- what is ruled out is a near-Roche lobe filling companion if 14.5\,days is the orbital period. Other scenarios, such as the long period being a precession period, the short spin period being the result of a merger rather than mass accretion, or strong wind accretion could still be possibilities.

\begin{figure*}
	\includegraphics[width=\textwidth]{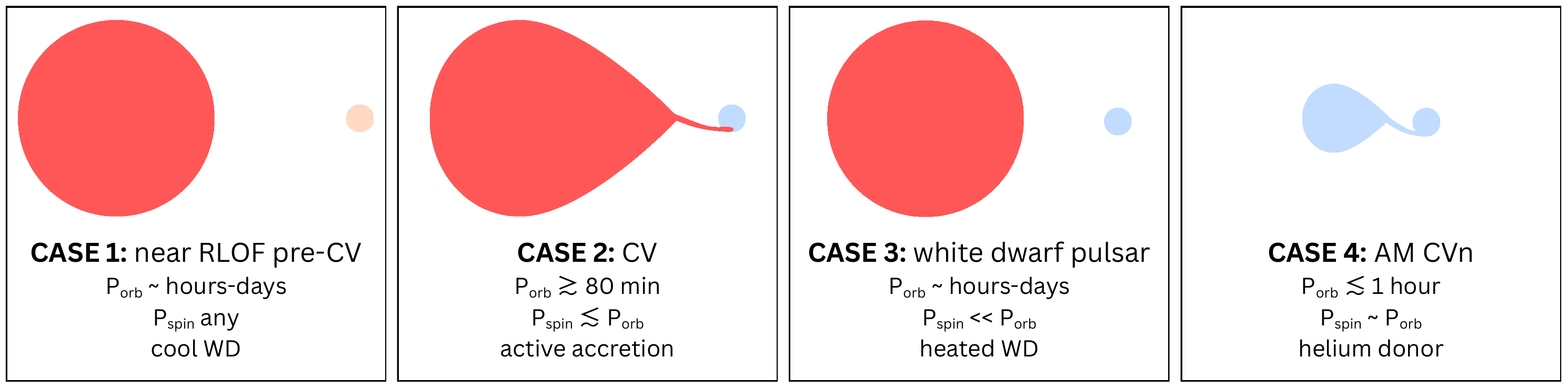}
    \caption{Illustrative view of the different types of white dwarf binaries that could be underlying sources in LPTs (not to scale), with their expected orbital and spin periods, as well as their main distinguishing characteristic highlighted in the text.}
    \label{fig:scenarios}
\end{figure*}

Looking at the remaining systems, the observed periods compared to theoretical constraints and to the properties of known populations of white dwarf binaries suggest all of them could be explained as binary systems in four different configurations (illustrated in Fig.~\ref{fig:scenarios}):

\begin{itemize}
    \item {\bf Case 1:} a pre-CV, where the system is still detached, and hence the white dwarf has not accreted substantially, but the separation is small enough for there to be interaction of the white dwarf (and its magnetosphere) with the companion's wind. Due to the lack of accretion leading to compressional heating, the white dwarf is expected to be cool, as it should be old enough for its magnetic field to have emerged. Expected orbital periods are of the order of hours for a main sequence companion, but increase to tens of hours or even days for evolved companions. The lack of accretion would also imply that the white dwarf spin can be slow (though tides should work towards synchronising it with the orbit, potentially resulting in spin-up).
    \item {\bf Case 2:} a CV, where the white dwarf accretes mass from a cool companion, which can be a main sequence or more evolved star, or a brown dwarf. The minimum orbital period for such a system is around 80~minutes, given that at this period the companion would have lost enough mass to become a brown dwarf, leading to the increase rather than decrease of the orbital period as a result of mass loss. However, the exact value of the orbital period minimum depends on a range of properties, including metallicity \citep{Kalomeni2016}, and can be as short as 40~min for low metallicity systems \citep{Nelson2018}. Therefore, with LPTs being detected at much larger distances and often in the Galactic plane, both of which are aspects that make optical observations challenging, it would not be surprising if their orbital period minimum is not the same as the optical CV population. CVs display active accretion, in the form of a disk or directly channeled along the magnetic field lines of the white dwarf, depending on the strength of the magnetic field (fields $\gtrsim 10$~MG are strong enough that the magnetosphere encompasses the whole binary, and no disk forms). As a result of accretion, the white dwarf experiences spin up, though with time it should spin down and eventually synchronise with the orbit.
    \item {\bf Case 3:} white dwarf pulsars, where the binary is detached, but the white dwarf has been spun up by recent accretion. The binary becomes detached likely due to the emergence of a magnetic field that facilitates transfer of angular momentum from the white dwarf spin to the orbit, resulting in measurable spin-down. Previous accretion has led to compressional heating of the white dwarf.
    \item {\bf Case 4:} an AM CVn binary, which is analogous to a CV, but where the donor is a degenerate star stripped down to its helium layers, allowing for much tighter orbits, with periods shorter than an hour and as short as $5$~min. At such short orbits, strong tides lead to spin-orbit synchronisation in relatively short timescales, though accretion can cause some level of asynchronicity.
\end{itemize}

Table~\ref{tab:class} indicates where each of the known LPTs fits based on their observed properties, shown in Table~\ref{tab:lpts} and discussed in Appendix~\ref{extra:notes}. Classifications are tentative in most cases, due to the lack of direct detection in the optical and in particular a confirmation of the orbital period.

In a few cases, radio observations alone can give indication of the nature of the period. For \lpt{18395} and \lpt{1555}, the detection of interpulses with distinct polarisation behaviour at phase $\sim$0.5 indicates that the observed radio period is a spin or beat, rather than orbital. Both of these sources showed brightness variations wherein the pulse morphologies evolved slowly (over days) and ceased after months. \lpt{1832} and \lpt{1755} showed similar behaviour in terms of pulse morphology and brightness variations. The variation of the rotation measure with the orbital phase of \lpt{1832} further supports the idea that this is a slightly asynchronous system, and \lpt{1755} was explicitly theorised to be such by \citet{McSweeney2025}. The simplest model for all four of these sources, and by extension any source that shows slow pulse brightness and morphology changes, but without clear orbital modulation at a different period, is that they are in a slightly asynchronous state. In this case, only the magnitude of the periodicity separates them into Case 2 ($P_\mathrm{spin} \approx P_\mathrm{orb} \gtrsim 80$~min) and Case 4 ($P_\mathrm{spin} \approx P_\mathrm{orb} \lesssim 80$~min). The pre-CV (Case 1) and white dwarf pulsars (Case 3), on the other hand, show very clear changes in pulse morphology pulse-to-pulse, or explicit orbital modulation. We suggest that the rate of change of the radio features can therefore be used distinguish between these cases, despite their lack of optical counterparts.

\begin{table*}
\centering
  \caption{Known LPTs, in order of discovery, indicating where they fit in the proposed binary framework (Fig.~\ref{fig:scenarios}). For some systems, more than one possibility is viable based on known properties. A question mark is shown for systems were the classification is only tentative and not yet confirmed by optical observations that detect the orbital period. \lpt{0750} is the only system that currently does not fit into our binary framework.}
  \label{tab:class}
\begin{tabular}{l|c|c|c|c|}
\cline{2-5}
                                                   & Case 1 & Case 2 & Case 3 & Case 4 \\ \hline
\multicolumn{1}{|l|}{GCRT J1745$-$3009}            &        &\checkmark?&        &        \\ \hline
\multicolumn{1}{|l|}{GLEAM-X J162759.5$-$523504.3} &        &        &        &\checkmark?\\ \hline
\multicolumn{1}{|l|}{GPM J1839-10}                 &        &        &\checkmark?&        \\ \hline
\multicolumn{1}{|l|}{ASKAP J193505.1+214841.0}     &        &\checkmark?&\checkmark?&\checkmark?\\ \hline
\multicolumn{1}{|l|}{GLEAM-X J0704-37}             &\checkmark&        &        &        \\ \hline
\multicolumn{1}{|l|}{ILT J1101+5521}               &\checkmark&        &        &        \\ \hline
\multicolumn{1}{|l|}{CHIME J0630+25}               &        &\checkmark?&\checkmark?&\checkmark?\\ \hline
\multicolumn{1}{|l|}{ASKAP J1832-0911}             &        &        &        &\checkmark?\\ \hline
\multicolumn{1}{|l|}{ASKAP J183950.5-075635.0}     &\checkmark?& \checkmark? & &        \\ \hline
\multicolumn{1}{|l|}{CHIME J1634+44}               &        &\checkmark?&        &\checkmark?\\ \hline
\multicolumn{1}{|l|}{ASKAP J144834-685644}         &        &\checkmark&        &        \\ \hline
\multicolumn{1}{|l|}{ASKAP J175534.9-252749.1}     &        &\checkmark?&        &\checkmark?\\ \hline
\multicolumn{1}{|l|}{ASKAP J165130.3-450520}       &\checkmark?&\checkmark?&\checkmark?&        \\ \hline
\multicolumn{1}{|l|}{ASKAP J170036.6-445758}       &\checkmark?&\checkmark?&\checkmark?&        \\ \hline
\multicolumn{1}{|l|}{ASKAP J142431.2$-$612611 }    &        &\checkmark?&\checkmark?& \checkmark?\\ \hline
\multicolumn{1}{|l|}{ASKAP J075024-205945}         &        &        &        &        \\ \hline
\multicolumn{1}{|l|}{ASKAP J174508.9-505149}       &        &\checkmark&        &        \\ \hline
\multicolumn{1}{|l|}{LPT J155543.7$-$563102}       &        &\checkmark?&        & \checkmark? \\ \hline
\multicolumn{1}{|l|}{GPM J071507-114153}           &        &        &\checkmark?&        \\ \hline
\end{tabular}
\end{table*}

\section{Summary and Conclusions}

We have investigated whether the observational properties of known LPTs are consistent white dwarf binaries taking into account both the characteristics of known binary populations and theoretical predictions for orbital configuration, with the assumption that the companion star should be near Roche lobe filling for radio emission mechanisms to be feasible. This assumption is supported by the population of LPTs confirmed to be white dwarf binaries, all of which are consistent with a Roche lobe filling factor $\gtrsim70$ per cent (Fig.~\ref{fig:rlof_mass}).

We find that neither X-ray nor optical/NIR constraints, when available, can rule out a white dwarf binary as the underlying radio source in known LPTs. The only exception is \lpt{0750}, for which a near Roche lobe filling companion should have been detected if the observed 14.5~day period is orbital in nature, which remains to be confirmed. For the remaining systems, the X-ray luminosities or upper limits are within typical ranges for accreting white dwarf binaries or white dwarf pulsars, optical limits are not deep enough to detect a white dwarf (in particular given the Galactic plane location of most LPTs), and NIR limits only rule out early-type companions. A preference for late-type companions is in good agreement with the observed periods, which are consistent with late-type near Roche lobe filling companions (Fig.~\ref{fig:rlof_period}). This is also in line with theoretical expectations that the white dwarf should be old enough for a magnetic field to have emerged \citep[which requires a cooling time of $\gtrsim$1~Gyr for typical white dwarf masses,][]{Castro-Tapia2026}. 

We propose a white dwarf framework that can explain the observed periods, companion type and white dwarf temperature (when available) of all known LPTs but \lpt{0750} (Figure~\ref{fig:scenarios} and Table~\ref{tab:class}). Systems showing a long (hours-days) period, with a cool white dwarf ($T_\mathrm{eff} \lesssim 10\,000$~K) not detected to be fast spinning, are consistent with pre-CVs, like \lpt{0704} and \lpt{1101} (Case 1). Short ($\gtrsim 80$~min) period systems, where the white dwarf is currently undergoing accretion, are consistent with CVs, like \lpt{174508} (Case 2). The white dwarf in these systems might be spinning up or down, depending on the balance between angular momentum gain/loss mechanisms, or might already be (nearly) synchronised. Detached systems where the white dwarf shows signs of previous accretion (fast spin and $T_\mathrm{eff} > 10\,000$~K) are consistent with white dwarf pulsars, as is the case for \lpt{1839} (Case 3). These systems are expected to be spinning down due to the absence of accretion. Finally, systems showing only a short period ($\lesssim 1$~h) are too compact to host a non-degenerate companion, but are consistent with AM~CVn binaries, where the donor is a helium star or white dwarf, as has been proposed for \lpt{1832} (Case 4). 

Case 4 is the most speculative scenario, as radio emission from AM~CVns is uncertain \citep{Sahu2026}. For the systems where a non-degenerate companion has not been ruled and there is no evidence that the observed period is orbital (which is the case for \lpt{1935} and \lpt{0630}), there remains the possibility that the known period is the spin rather than the orbit, and they could thus still be white dwarf pulsars or even actively accreting CVs. For systems where a non-degenerate companion has been ruled out \citep[\lpt{1627},][]{Lyman2025} or there is additional evidence that the observed period is orbital \citep[\lpt{1832},][]{Horvath2026b}, a search for the strong helium emission lines shown by AM~CVns could confirm, or rule out, their nature as white dwarf binaries. 

\section*{Acknowledgements}

We thank the anonymous reviewer for helpful comments that improved the quality of this manuscript. This work was funded by the Royal Society through an International Exchange grant (IES\textbackslash R2\textbackslash252202) awarded to IP and NHW and through a University Research Fellowship (URF\textbackslash R1\textbackslash 231496) held by IP.


\section*{Data Availability}

All data analysed in this work is publicly available. Plotting scripts for the figures included in the manuscript are available at \url{https://github.com/ipelisoli/lpts-as-wdbinaries}.



\bibliographystyle{mnras}
\bibliography{lpts} 

@ARTICLE{Bressan2012,
       author = {{Bressan}, Alessandro and {Marigo}, Paola and {Girardi}, L{\'e}o. and {Salasnich}, Bernardo and {Dal Cero}, Claudia and {Rubele}, Stefano and {Nanni}, Ambra},
        title = "{PARSEC: stellar tracks and isochrones with the PAdova and TRieste Stellar Evolution Code}",
      journal = {\mnras},
         year = 2012,
        month = nov,
       volume = {427},
       number = {1},
        pages = {127-145},
          doi = {10.1111/j.1365-2966.2012.21948.x},
archivePrefix = {arXiv},
       eprint = {1208.4498},
 primaryClass = {astro-ph.SR},
       adsurl = {https://ui.adsabs.harvard.edu/abs/2012MNRAS.427..127B}
}

@ARTICLE{Israel2002,
       author = {{Israel}, G.~L. and {Hummel}, W. and {Covino}, S. and {Campana}, S. and {Appenzeller}, I. and {G{\"a}ssler}, W. and {Mantel}, K.-H. and {Marconi}, G. and {Mauche}, C.~W. and {Munari}, U. and {Negueruela}, I. and {Nicklas}, H. and {Rupprecht}, G. and {Smart}, R.~L. and {Stahl}, O. and {Stella}, L.},
        title = "{RX J0806.3+1527: A double degenerate binary with the shortest known orbital period (321s)}",
      journal = {\aap},
         year = 2002,
        month = may,
       volume = {386},
        pages = {L13-L17},
          doi = {10.1051/0004-6361:20020314},
archivePrefix = {arXiv},
       eprint = {astro-ph/0203043},
 primaryClass = {astro-ph},
       adsurl = {https://ui.adsabs.harvard.edu/abs/2002A&A...386L..13I}
}

@ARTICLE{McSweeney2026,
       author = {{McSweeney}, Samuel J. and {Hurley-Walker}, Natasha and {Bahramian}, Arash and {Horv{\'a}th}, Csan{\'a}d and {Rea}, Nanda and {Rodriguez}, Antonio C. and {Pelisoli}, Ingrid},
        title = "{A long-period transient with a Sun-like companion}",
      journal = {Nature Astronomy},
         year = 2026,
        month = nov,
          doi = {10.1038/s41550-026-03016-z},
          url = {https://doi.org/10.1038/s41550-026-03016-z},
}

@ARTICLE{Horvath2026b,
       author = {{Horv{\'a}th}, Csan{\'a}d and {Hurley-Walker}, Natasha and {Wang}, Ziteng and {Zic}, Andrew and {Lenc}, Emil},
        title = "{Evidence for the binary nature of the long-period radio transient ASKAP/DART J1832-0911}",
      journal = {\pasa},
         year = 2026,
        month = oct,
       volume = {43},
          eid = {e127},
        pages = {e127},
          doi = {10.1017/pasa.2026.10266},
archivePrefix = {arXiv},
       eprint = {2609.11068},
 primaryClass = {astro-ph.HE},
       adsurl = {https://ui.adsabs.harvard.edu/abs/2026PASA...43..127H}
}

@ARTICLE{Schreiber2021,
       author = {{Schreiber}, Matthias R. and {Belloni}, Diogo and {G{\"a}nsicke}, Boris T. and {Parsons}, Steven G. and {Zorotovic}, Monica},
        title = "{The origin and evolution of magnetic white dwarfs in close binary stars}",
      journal = {Nature Astronomy},
         year = 2021,
        month = apr,
       volume = {5},
        pages = {648-654},
          doi = {10.1038/s41550-021-01346-8},
archivePrefix = {arXiv},
       eprint = {2104.14607},
 primaryClass = {astro-ph.SR},
       adsurl = {https://ui.adsabs.harvard.edu/abs/2021NatAs...5..648S}
}

@ARTICLE{Bagnulo2021,
       author = {{Bagnulo}, S. and {Landstreet}, J.~D.},
        title = "{New insight into the magnetism of degenerate stars from the analysis of a volume-limited sample of white dwarfs}",
      journal = {\mnras},
         year = 2021,
        month = nov,
       volume = {507},
       number = {4},
        pages = {5902-5951},
          doi = {10.1093/mnras/stab2046},
archivePrefix = {arXiv},
       eprint = {2106.11109},
 primaryClass = {astro-ph.SR},
       adsurl = {https://ui.adsabs.harvard.edu/abs/2021MNRAS.507.5902B}
}

@ARTICLE{Castro-Tapia2026,
       author = {{Castro-Tapia}, Matias and {Camisassa}, Maria and {Zhang}, Shu},
        title = "{Evolution of a Long-lived Deep-seated Main-sequence Magnetic Field during White Dwarf Cooling}",
      journal = {\apj},
         year = 2026,
        month = feb,
       volume = {998},
       number = {1},
          eid = {28},
        pages = {28},
          doi = {10.3847/1538-4357/ae2fb6},
archivePrefix = {arXiv},
       eprint = {2508.09268},
 primaryClass = {astro-ph.SR},
       adsurl = {https://ui.adsabs.harvard.edu/abs/2026ApJ...998...28C}
}

@ARTICLE{Smith1998,
       author = {{Smith}, D.~A. and {Dhillon}, V.~S.},
        title = "{The secondary stars in cataclysmic variables and low-mass X-ray binaries}",
      journal = {\mnras},
         year = 1998,
        month = dec,
       volume = {301},
       number = {3},
        pages = {767-781},
          doi = {10.1046/j.1365-8711.1998.02065.x},
archivePrefix = {arXiv},
       eprint = {astro-ph/9808217},
 primaryClass = {astro-ph},
       adsurl = {https://ui.adsabs.harvard.edu/abs/1998MNRAS.301..767S}
}

@ARTICLE{Pelisoli2022,
       author = {{Pelisoli}, Ingrid and {Marsh}, T.~R. and {Parsons}, S.~G. and {Aungwerojwit}, A. and {Ashley}, R.~P. and {Breedt}, E. and {Brown}, A.~J. and {Dhillon}, V.~S. and {Dyer}, M.~J. and {Green}, M.~J. and {Kerry}, P. and {Littlefair}, S.~P. and {Sahman}, D.~I. and {Shahbaz}, T. and {Wild}, J.~F. and {Chakpor}, A. and {Lakhom}, R.},
        title = "{Long-term photometric monitoring and spectroscopy of the white dwarf pulsar AR Scorpii}",
      journal = {\mnras},
         year = 2022,
        month = nov,
       volume = {516},
       number = {4},
        pages = {5052-5066},
          doi = {10.1093/mnras/stac2391},
archivePrefix = {arXiv},
       eprint = {2208.08450},
 primaryClass = {astro-ph.SR},
       adsurl = {https://ui.adsabs.harvard.edu/abs/2022MNRAS.516.5052P}
}

@ARTICLE{Rodriguez2025,
       author = {{Rodriguez}, Antonio C.},
        title = "{Spectroscopic detection of a 2.9-hour orbit in a long-period radio transient}",
      journal = {\aap},
         year = 2025,
        month = mar,
       volume = {695},
          eid = {L8},
        pages = {L8},
          doi = {10.1051/0004-6361/202553684},
archivePrefix = {arXiv},
       eprint = {2501.03315},
 primaryClass = {astro-ph.SR},
       adsurl = {https://ui.adsabs.harvard.edu/abs/2025A&A...695L...8R}
}

@ARTICLE{deRuiter2025,
       author = {{de Ruiter}, I. and {Rajwade}, K.~M. and {Bassa}, C.~G. and {Rowlinson}, A. and {Wijers}, R.~A.~M.~J. and {Kilpatrick}, C.~D. and {Stefansson}, G. and {Callingham}, J.~R. and {Hessels}, J.~W.~T. and {Clarke}, T.~E. and {Peters}, W. and {Wijnands}, R.~A.~D. and {Shimwell}, T.~W. and {ter Veen}, S. and {Morello}, V. and {Zeimann}, G.~R. and {Mahadevan}, S.},
        title = "{Sporadic radio pulses from a white dwarf binary at the orbital period}",
      journal = {Nature Astronomy},
         year = 2025,
        month = may,
       volume = {9},
        pages = {672-684},
          doi = {10.1038/s41550-025-02491-0},
archivePrefix = {arXiv},
       eprint = {2408.11536},
 primaryClass = {astro-ph.HE},
       adsurl = {https://ui.adsabs.harvard.edu/abs/2025NatAs...9..672D}
}

@ARTICLE{Yang2026,
       author = {{Yang}, Yuan-Pei},
        title = "{Magnetic White Dwarf─M Dwarf Binaries in Pre-mCV Phase as Special Population of Long-period Radio Transients}",
      journal = {\apj},
         year = 2026,
        month = jan,
       volume = {997},
       number = {1},
          eid = {124},
        pages = {124},
          doi = {10.3847/1538-4357/ae2864},
archivePrefix = {arXiv},
       eprint = {2509.09224},
 primaryClass = {astro-ph.HE},
       adsurl = {https://ui.adsabs.harvard.edu/abs/2026ApJ...997..124Y}
}

@ARTICLE{Eggleton1983,
       author = {{Eggleton}, P.~P.},
        title = "{Aproximations to the radii of Roche lobes.}",
      journal = {\apj},
         year = 1983,
        month = may,
       volume = {268},
        pages = {368-369},
          doi = {10.1086/160960},
       adsurl = {https://ui.adsabs.harvard.edu/abs/1983ApJ...268..368E}
}

@ARTICLE{CastroSegura2025,
       author = {{Castro Segura}, N. and {Pelisoli}, I. and {G{\"a}nsicke}, B.~T. and {Coppejans}, D.~L. and {Steeghs}, D. and {Aungwerojwit}, A. and {Inight}, K. and {Romero}, A. and {Sahu}, A. and {Dhillon}, V.~S. and {Munday}, J. and {Parsons}, S.~G. and {Kennedy}, M.~R. and {Green}, M.~J. and {Brown}, A.~J. and {Dyer}, M.~J. and {Pike}, E. and {Garbutt}, J.~A. and {Jarvis}, D. and {Kerry}, P. and {Littlefair}, S.~P. and {McCormac}, J. and {Sahman}, D.~I. and {Buckley}, D.~A.~H.},
        title = "{A sibling of AR Scorpii: SDSS J230641.47+244055.8 and the observational blueprint of white dwarf pulsars}",
      journal = {\mnras},
         year = 2025,
        month = nov,
       volume = {543},
       number = {3},
        pages = {2116-2129},
          doi = {10.1093/mnras/staf1511},
archivePrefix = {arXiv},
       eprint = {2506.20455},
 primaryClass = {astro-ph.SR},
       adsurl = {https://ui.adsabs.harvard.edu/abs/2025MNRAS.543.2116C}
}

@ARTICLE{Horvath2026a,
       author = {{Horv{\'a}th}, Csan{\'a}d and {Rea}, Nanda and {Hurley-Walker}, Natasha and {McSweeney}, Samuel J. and {Perley}, Richard A. and {Lenc}, Emil},
        title = "{A binary model of long-period radio transients and white dwarf pulsars}",
      journal = {Nature Astronomy},
         year = 2026,
        month = apr,
       volume = {10},
        pages = {522-530},
          doi = {10.1038/s41550-025-02760-y},
archivePrefix = {arXiv},
       eprint = {2507.15352},
 primaryClass = {astro-ph.HE},
       adsurl = {https://ui.adsabs.harvard.edu/abs/2026NatAs..10..522H}
}

@ARTICLE{Hyman2005,
       author = {{Hyman}, Scott D. and {Lazio}, T. Joseph W. and {Kassim}, Namir E. and {Ray}, Paul S. and {Markwardt}, Craig B. and {Yusef-Zadeh}, Farhad},
        title = "{A powerful bursting radio source towards the Galactic Centre}",
      journal = {\nat},
         year = 2005,
        month = mar,
       volume = {434},
       number = {7029},
        pages = {50-52},
          doi = {10.1038/nature03400},
archivePrefix = {arXiv},
       eprint = {astro-ph/0503052},
 primaryClass = {astro-ph},
       adsurl = {https://ui.adsabs.harvard.edu/abs/2005Natur.434...50H}
}

@ARTICLE{Spreeuw2009,
       author = {{Spreeuw}, H. and {Scheers}, B. and {Braun}, R. and {Wijers}, R.~A.~M.~J. and {Miller-Jones}, J.~C.~A. and {Stappers}, B.~W. and {Fender}, R.~P.},
        title = "{A new perspective on GCRT J1745-3009}",
      journal = {\aap},
         year = 2009,
        month = aug,
       volume = {502},
       number = {2},
        pages = {549-558},
          doi = {10.1051/0004-6361/200810449},
archivePrefix = {arXiv},
       eprint = {0903.3745},
 primaryClass = {astro-ph.GA},
       adsurl = {https://ui.adsabs.harvard.edu/abs/2009A&A...502..549S}
}

@ARTICLE{Kaplan2008,
       author = {{Kaplan}, D.~L. and {Hyman}, S.~D. and {Roy}, S. and {Bandyopadhyay}, R.~M. and {Chakrabarty}, D. and {Kassim}, N.~E. and {Lazio}, T.~J.~W. and {Ray}, P.~S.},
        title = "{A Search for the Near-Infrared Counterpart to GCRT J1745-3009}",
      journal = {\apj},
         year = 2008,
        month = nov,
       volume = {687},
       number = {1},
        pages = {262-271},
          doi = {10.1086/591436},
archivePrefix = {arXiv},
       eprint = {0807.1507},
 primaryClass = {astro-ph},
       adsurl = {https://ui.adsabs.harvard.edu/abs/2008ApJ...687..262K}
}

@ARTICLE{Lyman2025,
       author = {{Lyman}, J.~D. and {Dhillon}, V.~S. and {Kamann}, S. and {Chrimes}, A.~A. and {Levan}, A.~J. and {Pelisoli}, I. and {Steeghs}, D.~T.~H. and {Wiersema}, K.},
        title = "{Constraints on optical and near-infrared variability in the localization of the long-period radio transient GLEAM-X J1627-52}",
      journal = {\mnras},
         year = 2025,
        month = apr,
       volume = {538},
       number = {2},
        pages = {925-942},
          doi = {10.1093/mnras/staf325},
archivePrefix = {arXiv},
       eprint = {2502.14688},
 primaryClass = {astro-ph.SR},
       adsurl = {https://ui.adsabs.harvard.edu/abs/2025MNRAS.538..925L}
}

@ARTICLE{Hurley-Walker2022,
       author = {{Hurley-Walker}, N. and {Zhang}, X. and {Bahramian}, A. and {McSweeney}, S.~J. and {O'Doherty}, T.~N. and {Hancock}, P.~J. and {Morgan}, J.~S. and {Anderson}, G.~E. and {Heald}, G.~H. and {Galvin}, T.~J.},
        title = "{A radio transient with unusually slow periodic emission}",
      journal = {\nat},
         year = 2022,
        month = jan,
       volume = {601},
       number = {7894},
        pages = {526-530},
          doi = {10.1038/s41586-021-04272-x},
archivePrefix = {arXiv},
       eprint = {2503.08033},
 primaryClass = {astro-ph.HE},
       adsurl = {https://ui.adsabs.harvard.edu/abs/2022Natur.601..526H}
}

@ARTICLE{Hurley-Walker2023,
       author = {{Hurley-Walker}, N. and {Rea}, N. and {McSweeney}, S.~J. and {Meyers}, B.~W. and {Lenc}, E. and {Heywood}, I. and {Hyman}, S.~D. and {Men}, Y.~P. and {Clarke}, T.~E. and {Coti Zelati}, F. and {Price}, D.~C. and {Horv{\'a}th}, C. and {Galvin}, T.~J. and {Anderson}, G.~E. and {Bahramian}, A. and {Barr}, E.~D. and {Bhat}, N.~D.~R. and {Caleb}, M. and {Dall'Ora}, M. and {de Martino}, D. and {Giacintucci}, S. and {Morgan}, J.~S. and {Rajwade}, K.~M. and {Stappers}, B. and {Williams}, A.},
        title = "{A long-period radio transient active for three decades}",
      journal = {\nat},
         year = 2023,
        month = jul,
       volume = {619},
       number = {7970},
        pages = {487-490},
          doi = {10.1038/s41586-023-06202-5},
archivePrefix = {arXiv},
       eprint = {2503.08036},
 primaryClass = {astro-ph.HE},
       adsurl = {https://ui.adsabs.harvard.edu/abs/2023Natur.619..487H}
}

@ARTICLE{Caleb2024,
       author = {{Caleb}, M. and {Lenc}, E. and {Kaplan}, D.~L. and {Murphy}, T. and {Men}, Y.~P. and {Shannon}, R.~M. and {Ferrario}, L. and {Rajwade}, K.~M. and {Clarke}, T.~E. and {Giacintucci}, S. and {Hurley-Walker}, N. and {Hyman}, S.~D. and {Lower}, M.~E. and {McSweeney}, Sam and {Ravi}, V. and {Barr}, E.~D. and {Buchner}, S. and {Flynn}, C.~M.~L. and {Hessels}, J.~W.~T. and {Kramer}, M. and {Pritchard}, J. and {Stappers}, B.~W.},
        title = "{An emission-state-switching radio transient with a 54-minute period}",
      journal = {Nature Astronomy},
         year = 2024,
        month = sep,
       volume = {8},
        pages = {1159-1168},
          doi = {10.1038/s41550-024-02277-w},
archivePrefix = {arXiv},
       eprint = {2407.12266},
 primaryClass = {astro-ph.HE},
       adsurl = {https://ui.adsabs.harvard.edu/abs/2024NatAs...8.1159C}
}

@ARTICLE{Dong2025a,
       author = {{Dong}, Fengqiu Adam and {Clarke}, Tracy E. and {Curtin}, Alice and {Kumar}, Ajay and {Mckinven}, Ryan and {Shin}, Kaitlyn and {Stairs}, Ingrid and {Brar}, Charanjot and {Burdge}, Kevin and {Chatterjee}, Shami and {Cook}, Amanda M. and {Fonseca}, Emmanuel and {Gaensler}, B.~M. and {Hessels}, Jason W. and {Kaspi}, Victoria M. and {Lazda}, Mattias and {Main}, Robert and {Masui}, Kiyoshi W. and {McKee}, James W. and {Meyers}, Bradley W. and {Pearlman}, Aaron B. and {Ransom}, Scott M. and {Scholz}, Paul and {Smith}, Kendrick M. and {Tan}, Chia Min},
        title = "{CHIME/Fast Radio Burst/Pulsar Discovery of a Nearby Long-period Radio Transient with a Timing Glitch}",
      journal = {\apjl},
         year = 2025,
        month = sep,
       volume = {990},
       number = {2},
          eid = {L49},
        pages = {L49},
          doi = {10.3847/2041-8213/adfa8e},
archivePrefix = {arXiv},
       eprint = {2407.07480},
 primaryClass = {astro-ph.HE},
       adsurl = {https://ui.adsabs.harvard.edu/abs/2025ApJ...990L..49D}
}

@ARTICLE{Rodriguez2026,
       author = {{Rodriguez}, Antonio C. and {El-Badry}, Kareem and {de Ruiter}, Iris and {Rajwade}, Kaustubh and {Berger}, Edo and {Connor}, Liam and {Hurley-Walker}, Natasha},
        title = "{White dwarf + M dwarf Detached Binaries in Long Period Radio Transients: Observed Binary Parameters, Evolution, and Population Constraints}",
      journal = {arXiv e-prints},
         year = 2026,
        month = apr,
          eid = {arXiv:2604.18688},
        pages = {arXiv:2604.18688},
          doi = {10.48550/arXiv.2604.18688},
archivePrefix = {arXiv},
       eprint = {2604.18688},
 primaryClass = {astro-ph.SR},
       adsurl = {https://ui.adsabs.harvard.edu/abs/2026arXiv260418688R}
}

@ARTICLE{Hurley-Walker2024,
       author = {{Hurley-Walker}, N. and {McSweeney}, S.~J. and {Bahramian}, A. and {Rea}, N. and {Horv{\'a}th}, C. and {Buchner}, S. and {Williams}, A. and {Meyers}, B.~W. and {Strader}, Jay and {Aydi}, Elias and {Urquhart}, Ryan and {Chomiuk}, Laura and {Galvin}, T.~J. and {Coti Zelati}, F. and {Bailes}, Matthew},
        title = "{A 2.9 hr Periodic Radio Transient with an Optical Counterpart}",
      journal = {\apjl},
         year = 2024,
        month = dec,
       volume = {976},
       number = {2},
          eid = {L21},
        pages = {L21},
          doi = {10.3847/2041-8213/ad890e},
archivePrefix = {arXiv},
       eprint = {2408.15757},
 primaryClass = {astro-ph.SR},
       adsurl = {https://ui.adsabs.harvard.edu/abs/2024ApJ...976L..21H}
}

@ARTICLE{Wang2025,
       author = {{Wang}, Ziteng and {Rea}, Nanda and {Bao}, Tong and {Kaplan}, David L. and {Lenc}, Emil and {Wadiasingh}, Zorawar and {Hare}, Jeremy and {Zic}, Andrew and {Anumarlapudi}, Akash and {Bera}, Apurba and {Beniamini}, Paz and {Cooper}, A.~J. and {Clarke}, Tracy E. and {Deller}, Adam T. and {Dawson}, J.~R. and {Glowacki}, Marcin and {Hurley-Walker}, Natasha and {McSweeney}, S.~J. and {Polisensky}, Emil J. and {Peters}, Wendy M. and {Younes}, George and {Bannister}, Keith W. and {Caleb}, Manisha and {Dage}, Kristen C. and {James}, Clancy W. and {Kasliwal}, Mansi M. and {Karambelkar}, Viraj and {Lower}, Marcus E. and {Mori}, Kaya and {Ocker}, Stella Koch and {P{\'e}rez-Torres}, Miguel and {Qiu}, Hao and {Rose}, Kovi and {Shannon}, Ryan M. and {Taub}, Rhianna and {Wang}, Fayin and {Wang}, Yuanming and {Zhao}, Zhenyin and {Bhat}, N.~D. Ramesh and {Dobie}, Dougal and {Driessen}, Laura N. and {Murphy}, Tara and {Jaini}, Akhil and {Deng}, Xinping and {Jahns-Schindler}, Joscha N. and {Lee}, Y.~W. Joshua and {Pritchard}, Joshua and {Tuthill}, John and {Thyagarajan}, Nithyanandan},
        title = "{Detection of X-ray emission from a bright long-period radio transient}",
      journal = {\nat},
         year = 2025,
        month = jun,
       volume = {642},
       number = {8068},
        pages = {583-586},
          doi = {10.1038/s41586-025-09077-w},
archivePrefix = {arXiv},
       eprint = {2411.16606},
 primaryClass = {astro-ph.HE},
       adsurl = {https://ui.adsabs.harvard.edu/abs/2025Natur.642..583W}
}

@ARTICLE{Lee2025,
       author = {{Lee}, Y.~W.~J. and {Caleb}, M. and {Murphy}, Tara and {Lenc}, E. and {Kaplan}, D.~L. and {Ferrario}, L. and {Wadiasingh}, Z. and {Anumarlapudi}, A. and {Hurley-Walker}, N. and {Karambelkar}, V. and {Ocker}, S.~K. and {McSweeney}, S. and {Qiu}, H. and {Rajwade}, K.~M. and {Zic}, A. and {Bannister}, K.~W. and {Bhat}, N.~D.~R. and {Deller}, A. and {Dobie}, D. and {Driessen}, L.~N. and {Gendreau}, K. and {Glowacki}, M. and {Gupta}, V. and {Jahns-Schindler}, J.~N. and {Jaini}, A. and {James}, C.~W. and {Kasliwal}, M.~M. and {Lower}, M.~E. and {Shannon}, R.~M. and {Uttarkar}, P.~A. and {Wang}, Y. and {Wang}, Z.},
        title = "{The emission of interpulses by a 6.45-h-period coherent radio transient}",
      journal = {Nature Astronomy},
         year = 2025,
        month = mar,
       volume = {9},
        pages = {393-405},
          doi = {10.1038/s41550-024-02452-z},
archivePrefix = {arXiv},
       eprint = {2501.09133},
 primaryClass = {astro-ph.HE},
       adsurl = {https://ui.adsabs.harvard.edu/abs/2025NatAs...9..393L}
}

@ARTICLE{Bloot2025,
       author = {{Bloot}, S. and {Vedantham}, H.~K. and {Bassa}, C.~G. and {Callingham}, J.~R. and {Best}, W.~M.~J. and {Liu}, M.~C. and {Magnier}, E.~A. and {Shimwell}, T.~W. and {Dupuy}, T.~J.},
        title = "{Strongly polarised radio pulses from a new white-dwarf-hosting long-period transient}",
      journal = {\aap},
         year = 2025,
        month = jul,
       volume = {699},
          eid = {A341},
        pages = {A341},
          doi = {10.1051/0004-6361/202555131},
archivePrefix = {arXiv},
       eprint = {2507.05078},
 primaryClass = {astro-ph.HE},
       adsurl = {https://ui.adsabs.harvard.edu/abs/2025A&A...699A.341B}
}

@ARTICLE{Dong2025b,
       author = {{Dong}, Fengqiu Adam and {Shin}, Kaitlyn and {Law}, Casey and {Ng}, Mason and {Stairs}, Ingrid and {Bower}, Geoffrey and {Cassity}, Alyssa and {Fonseca}, Emmanuel and {Gaensler}, B.~M. and {Hessels}, Jason W.~T. and {Kaspi}, Victoria M. and {Kharel}, Bikash and {Leung}, Calvin and {Main}, Robert A. and {Masui}, Kiyoshi W. and {McKee}, James W. and {Meyers}, Bradley W. and {Modilim}, Obinna and {Pandhi}, Ayush and {Pearlman}, Aaron B. and {Ransom}, Scott M. and {Scholz}, Paul and {Smith}, Kendrick},
        title = "{CHIME/Fast Radio Burst Discovery of an Unusual Circularly Polarized Long-period Radio Transient with an Accelerating Spin Period}",
      journal = {\apjl},
         year = 2025,
        month = jul,
       volume = {988},
       number = {1},
          eid = {L29},
        pages = {L29},
          doi = {10.3847/2041-8213/adeaab},
archivePrefix = {arXiv},
       eprint = {2507.05139},
 primaryClass = {astro-ph.HE},
       adsurl = {https://ui.adsabs.harvard.edu/abs/2025ApJ...988L..29D}
}

@ARTICLE{Anumarlapudi2025,
       author = {{Anumarlapudi}, Akash and {Kaplan}, David L. and {Rea}, Nanda and {Erasmus}, Nicolas and {Kelson}, Daniel and {Ocker}, Stella Koch and {Lenc}, Emil and {Dobie}, Dougal and {Hurley-Walker}, Natasha and {Sivakoff}, Gregory and {Buckley}, David A.~H. and {Murphy}, Tara and {Pritchard}, Joshua and {Driessen}, Laura and {Rose}, Kovi and {Zic}, Andrew},
        title = "{ASKAP J144834{\ensuremath{-}}685644: a newly discovered long period radio transient detected from radio to X-rays}",
      journal = {\mnras},
         year = 2025,
        month = sep,
       volume = {542},
       number = {2},
        pages = {1208-1232},
          doi = {10.1093/mnras/staf1227},
archivePrefix = {arXiv},
       eprint = {2507.13453},
 primaryClass = {astro-ph.HE},
       adsurl = {https://ui.adsabs.harvard.edu/abs/2025MNRAS.542.1208A}
}

@ARTICLE{Dobie2024,
       author = {{Dobie}, Dougal and {Zic}, Andrew and {Oswald}, Lucy S. and {Pritchard}, Joshua and {Lower}, Marcus E. and {Wang}, Ziteng and {Qiu}, Hao and {Hurley-Walker}, Natasha and {Wang}, Yuanming and {Lenc}, Emil and {Kaplan}, David L. and {Anumarlapudi}, Akash and {Auchettl}, Katie and {Bailes}, Matthew and {Cameron}, Andrew D. and {Cooke}, Jeffrey and {Deller}, Adam and {Driessen}, Laura N. and {Freeburn}, James and {Murphy}, Tara and {Shannon}, Ryan M. and {Stewart}, Adam J.},
        title = "{A two-minute burst of highly polarized radio emission originating from low Galactic latitude}",
      journal = {\mnras},
         year = 2024,
        month = nov,
       volume = {535},
       number = {1},
        pages = {909-923},
          doi = {10.1093/mnras/stae2376},
archivePrefix = {arXiv},
       eprint = {2406.12352},
 primaryClass = {astro-ph.SR},
       adsurl = {https://ui.adsabs.harvard.edu/abs/2024MNRAS.535..909D}
}

@ARTICLE{McSweeney2025,
       author = {{McSweeney}, Samuel J. and {Hurley-Walker}, Natasha and {Horv{\'a}th}, Csan{\'a}d and {Anumarlapudi}, Akash and {Waszewski}, Angie and {Dobie}, Dougal and {Kaplan}, David L. and {Morgan}, John and {Rose}, Kovi and {Wang}, Ziteng},
        title = "{A new long-period radio transient: discovery of pulses repeating every 1.16 h from ASKAP J175534.9{\ensuremath{-}}252749.1}",
      journal = {\mnras},
         year = 2025,
        month = sep,
       volume = {542},
       number = {1},
        pages = {203-214},
          doi = {10.1093/mnras/staf1203},
archivePrefix = {arXiv},
       eprint = {2507.14448},
 primaryClass = {astro-ph.HE},
       adsurl = {https://ui.adsabs.harvard.edu/abs/2025MNRAS.542..203M}
}

@ARTICLE{Wang2026,
       author = {{Wang}, Yuanming and {Dobie}, Dougal and {Murphy}, Tara and {Lenc}, Emil and {Kaplan}, David L. and {Pritchard}, Joshua and {Mitchell}, Daniel and {Raja}, Wasim and {Whiting}, Matthew and {Cole}, Owen and {Hancock}, Paul J. and {Hu}, Jiting and {Lee}, Yu Wing Joshua and {Massen-Hane}, Alex and {Saleheen}, Shibli and {Shao}, Raymond and {Zhang}, Lei and {Bathula}, Adarsh and {Caleb}, Manisha and {Girgaonkar}, Raghav and {Gulati}, Ashna and {Hurley-Walker}, Natasha and {de Ruiter}, Iris and {Shannon}, Ryan M. and {Sivakoff}, Gregory R.},
        title = "{VASTER: The ASKAP real-time fast-imaging pipeline -- overview and discovery of two long period transients}",
      journal = {arXiv e-prints},
         year = 2026,
        month = jun,
          eid = {arXiv:2606.20067},
        pages = {arXiv:2606.20067},
          doi = {10.48550/arXiv.2606.20067},
archivePrefix = {arXiv},
       eprint = {2606.20067},
 primaryClass = {astro-ph.IM},
       adsurl = {https://ui.adsabs.harvard.edu/abs/2026arXiv260620067W}
}

@ARTICLE{Anumarlapudi2026,
       author = {{Anumarlapudi}, Akash and {Kaplan}, David L. and {Hurley-Walker}, Natasha and {Ocker}, Stella Koch and {Kelson}, Daniel and {Dobie}, Dougal and {Driessen}, Laura and {Murphy}, Tara and {Pritchard}, Joshua},
        title = "{A Sample of Short-lived Galactic Radio Transients from ASKAP VAST}",
      journal = {\apj},
         year = 2026,
        month = may,
       volume = {1003},
       number = {1},
          eid = {91},
        pages = {91},
          doi = {10.3847/1538-4357/ae6112},
archivePrefix = {arXiv},
       eprint = {2604.11881},
 primaryClass = {astro-ph.HE},
       adsurl = {https://ui.adsabs.harvard.edu/abs/2026ApJ..1003...91A}
}

@ARTICLE{Knigge2026,
       author = {{Knigge}, Christian and {Scaringi}, Simone and {Castro Segura}, Noel and {de Martino}, Domitilla and {Veresvarska}, Martina},
        title = "{The Long-Period Radio Transient and Cataclysmic Variable ASKAP J1745-5051: Evidence for a 15,000 K White Dwarf and a Sub-Stellar Donor}",
      journal = {arXiv e-prints},
         year = 2026,
        month = jun,
          eid = {arXiv:2606.28993},
        pages = {arXiv:2606.28993},
          doi = {10.48550/arXiv.2606.28993},
archivePrefix = {arXiv},
       eprint = {2606.28993},
 primaryClass = {astro-ph.SR},
       adsurl = {https://ui.adsabs.harvard.edu/abs/2026arXiv260628993K}
}

@ARTICLE{Rose2026,
       author = {{Rose}, Kovi and {Pritchard}, Joshua and {Murphy}, Tara and {Driessen}, L.~N. and {Kaplan}, D.~L. and {Caleb}, M. and {Wang}, Ziteng and {Zic}, A. and {Andreoni}, I. and {Carney}, J. and {Barlow}, B.~N. and {Dobie}, D. and {Gu}, M. and {Heald}, G. and {Huber}, D. and {Lenc}, E. and {Leung}, J.~K. and {Lu}, W. and {Momose}, R. and {Pedersen}, M.~G. and {Qu}, Y. and {Rea}, N. and {de Ruiter}, I. and {Shaji}, K. and {Sivakoff}, G.~R. and {Thomson}, A.~J.~M. and {Wang}, Y.~L. and {Yang}, G.~J. and {Zahedy}, F.},
        title = "{Periodic radio and X-ray emission from an accreting white dwarf binary}",
      journal = {Nature Astronomy},
         year = 2026,
        month = jun,
          doi = {10.1038/s41550-026-02882-x},
       adsurl = {https://ui.adsabs.harvard.edu/abs/2026NatAs.tmp..117R}
}

@ARTICLE{Rea2026,
       author = {{Rea}, Nanda and {Hurley-Walker}, Natasha and {Caleb}, Manisha},
        title = "{Long period transients (LPTs): A comprehensive review}",
      journal = {Journal of High Energy Astrophysics},
         year = 2026,
        month = apr,
       volume = {52},
          eid = {100566},
        pages = {100566},
          doi = {10.1016/j.jheap.2026.100566},
archivePrefix = {arXiv},
       eprint = {2601.10393},
 primaryClass = {astro-ph.HE},
       adsurl = {https://ui.adsabs.harvard.edu/abs/2026JHEAp..5200566R}
}

@ARTICLE{Rea2012,
       author = {{Rea}, Nanda and {Pons}, Jos{\'e} A. and {Torres}, Diego F. and {Turolla}, Roberto},
        title = "{The Fundamental Plane for Radio Magnetars}",
      journal = {\apjl},
         year = 2012,
        month = mar,
       volume = {748},
       number = {1},
          eid = {L12},
        pages = {L12},
          doi = {10.1088/2041-8205/748/1/L12},
archivePrefix = {arXiv},
       eprint = {1202.3069},
 primaryClass = {astro-ph.GA},
       adsurl = {https://ui.adsabs.harvard.edu/abs/2012ApJ...748L..12R}
}

@ARTICLE{Cooper2024,
       author = {{Cooper}, A.~J. and {Wadiasingh}, Z.},
        title = "{Beyond the Rotational Deathline: Radio Emission from Ultra-long Period Magnetars}",
      journal = {\mnras},
         year = 2024,
        month = sep,
       volume = {533},
       number = {2},
        pages = {2133-2155},
          doi = {10.1093/mnras/stae1813},
archivePrefix = {arXiv},
       eprint = {2406.04135},
 primaryClass = {astro-ph.HE},
       adsurl = {https://ui.adsabs.harvard.edu/abs/2024MNRAS.533.2133C}
}

@ARTICLE{Rea2024,
       author = {{Rea}, N. and {Hurley-Walker}, N. and {Pardo-Araujo}, C. and {Ronchi}, M. and {Graber}, V. and {Coti Zelati}, F. and {de Martino}, D. and {Bahramian}, A. and {McSweeney}, S.~J. and {Galvin}, T.~J. and {Hyman}, S.~D. and {Dall'Ora}, M.},
        title = "{Long-period Radio Pulsars: Population Study in the Neutron Star and White Dwarf Rotating Dipole Scenarios}",
      journal = {\apj},
         year = 2024,
        month = feb,
       volume = {961},
       number = {2},
          eid = {214},
        pages = {214},
          doi = {10.3847/1538-4357/ad165d},
archivePrefix = {arXiv},
       eprint = {2307.10351},
 primaryClass = {astro-ph.HE},
       adsurl = {https://ui.adsabs.harvard.edu/abs/2024ApJ...961..214R}
}

@ARTICLE{Coppejans2016,
       author = {{Coppejans}, Deanne L. and {K{\"o}rding}, Elmar G. and {Miller-Jones}, James C.~A. and {Rupen}, Michael P. and {Sivakoff}, Gregory R. and {Knigge}, Christian and {Groot}, Paul J. and {Woudt}, Patrick A. and {Waagen}, Elizabeth O. and {Templeton}, Matthew},
        title = "{Dwarf nova-type cataclysmic variable stars are significant radio emitters}",
      journal = {\mnras},
         year = 2016,
        month = dec,
       volume = {463},
       number = {2},
        pages = {2229-2241},
          doi = {10.1093/mnras/stw2133},
archivePrefix = {arXiv},
       eprint = {1608.06295},
 primaryClass = {astro-ph.SR},
       adsurl = {https://ui.adsabs.harvard.edu/abs/2016MNRAS.463.2229C}
}

@ARTICLE{Coppejans2015,
       author = {{Coppejans}, Deanne L. and {K{\"o}rding}, Elmar G. and {Miller-Jones}, James C.~A. and {Rupen}, Michael P. and {Knigge}, Christian and {Sivakoff}, Gregory R. and {Groot}, Paul J.},
        title = "{Novalike cataclysmic variables are significant radio emitters}",
      journal = {\mnras},
         year = 2015,
        month = aug,
       volume = {451},
       number = {4},
        pages = {3801-3813},
          doi = {10.1093/mnras/stv1225},
archivePrefix = {arXiv},
       eprint = {1506.00003},
 primaryClass = {astro-ph.SR},
       adsurl = {https://ui.adsabs.harvard.edu/abs/2015MNRAS.451.3801C}
}

@ARTICLE{Ridder2023,
       author = {{Ridder}, M.~E. and {Heinke}, C.~O. and {Sivakoff}, G.~R. and {Hughes}, A.~K.},
        title = "{Radio detections of two unusual cataclysmic variables in the VLA Sky Survey}",
      journal = {\mnras},
         year = 2023,
        month = mar,
       volume = {519},
       number = {4},
        pages = {5922-5930},
          doi = {10.1093/mnras/stad038},
archivePrefix = {arXiv},
       eprint = {2303.01438},
 primaryClass = {astro-ph.HE},
       adsurl = {https://ui.adsabs.harvard.edu/abs/2023MNRAS.519.5922R}
}

@ARTICLE{Knigge2011,
       author = {{Knigge}, Christian and {Baraffe}, Isabelle and {Patterson}, Joseph},
        title = "{The Evolution of Cataclysmic Variables as Revealed by Their Donor Stars}",
      journal = {\apjs},
         year = 2011,
        month = jun,
       volume = {194},
       number = {2},
          eid = {28},
        pages = {28},
          doi = {10.1088/0067-0049/194/2/28},
archivePrefix = {arXiv},
       eprint = {1102.2440},
 primaryClass = {astro-ph.SR},
       adsurl = {https://ui.adsabs.harvard.edu/abs/2011ApJS..194...28K}
}

@ARTICLE{Marsh2016,
       author = {{Marsh}, T.~R. and {G{\"a}nsicke}, B.~T. and {H{\"u}mmerich}, S. and {Hambsch}, F.-J. and {Bernhard}, K. and {Lloyd}, C. and {Breedt}, E. and {Stanway}, E.~R. and {Steeghs}, D.~T. and {Parsons}, S.~G. and {Toloza}, O. and {Schreiber}, M.~R. and {Jonker}, P.~G. and {van Roestel}, J. and {Kupfer}, T. and {Pala}, A.~F. and {Dhillon}, V.~S. and {Hardy}, L.~K. and {Littlefair}, S.~P. and {Aungwerojwit}, A. and {Arjyotha}, S. and {Koester}, D. and {Bochinski}, J.~J. and {Haswell}, C.~A. and {Frank}, P. and {Wheatley}, P.~J.},
        title = "{A radio-pulsing white dwarf binary star}",
      journal = {\nat},
         year = 2016,
        month = sep,
       volume = {537},
       number = {7620},
        pages = {374-377},
          doi = {10.1038/nature18620},
archivePrefix = {arXiv},
       eprint = {1607.08265},
 primaryClass = {astro-ph.SR},
       adsurl = {https://ui.adsabs.harvard.edu/abs/2016Natur.537..374M}
}

@ARTICLE{Schwope2023,
       author = {{Schwope}, A. and {Marsh}, T.~R. and {Standke}, A. and {Pelisoli}, I. and {Potter}, S. and {Buckley}, D. and {Munday}, J. and {Dhillon}, V.},
        title = "{X-ray properties of the white dwarf pulsar eRASSU J191213.9‒441044}",
      journal = {\aap},
         year = 2023,
        month = jun,
       volume = {674},
          eid = {L9},
        pages = {L9},
          doi = {10.1051/0004-6361/202346589},
archivePrefix = {arXiv},
       eprint = {2306.09732},
 primaryClass = {astro-ph.HE},
       adsurl = {https://ui.adsabs.harvard.edu/abs/2023A&A...674L...9S}
}

@ARTICLE{Pelisoli2023,
       author = {{Pelisoli}, Ingrid and {Marsh}, T.~R. and {Buckley}, David A.~H. and {Heywood}, I. and {Potter}, Stephen. B. and {Schwope}, Axel and {Brink}, Jaco and {Standke}, Annie and {Woudt}, P.~A. and {Parsons}, S.~G. and {Green}, M.~J. and {Kepler}, S.~O. and {Munday}, James and {Romero}, A.~D. and {Breedt}, E. and {Brown}, A.~J. and {Dhillon}, V.~S. and {Dyer}, M.~J. and {Kerry}, P. and {Littlefair}, S.~P. and {Sahman}, D.~I. and {Wild}, J.~F.},
        title = "{A 5.3-min-period pulsing white dwarf in a binary detected from radio to X-rays}",
      journal = {Nature Astronomy},
         year = 2023,
        month = aug,
       volume = {7},
        pages = {931-942},
          doi = {10.1038/s41550-023-01995-x},
archivePrefix = {arXiv},
       eprint = {2306.09272},
 primaryClass = {astro-ph.SR},
       adsurl = {https://ui.adsabs.harvard.edu/abs/2023NatAs...7..931P}
}

@ARTICLE{Pala2020,
       author = {{Pala}, A.~F. and {G{\"a}nsicke}, B.~T. and {Breedt}, E. and {Knigge}, C. and {Hermes}, J.~J. and {Gentile Fusillo}, N.~P. and {Hollands}, M.~A. and {Naylor}, T. and {Pelisoli}, I. and {Schreiber}, M.~R. and {Toonen}, S. and {Aungwerojwit}, A. and {Cukanovaite}, E. and {Dennihy}, E. and {Manser}, C.~J. and {Pretorius}, M.~L. and {Scaringi}, S. and {Toloza}, O.},
        title = "{A Volume-limited Sample of Cataclysmic Variables from Gaia DR2: Space Density and Population Properties}",
      journal = {\mnras},
         year = 2020,
        month = may,
       volume = {494},
       number = {3},
        pages = {3799-3827},
          doi = {10.1093/mnras/staa764},
archivePrefix = {arXiv},
       eprint = {1907.13152},
 primaryClass = {astro-ph.SR},
       adsurl = {https://ui.adsabs.harvard.edu/abs/2020MNRAS.494.3799P}
}

@ARTICLE{Schreiber2023,
       author = {{Schreiber}, Matthias R. and {Belloni}, Diogo and {van Roestel}, Jan},
        title = "{Period bouncers as detached magnetic cataclysmic variables}",
      journal = {\aap},
         year = 2023,
        month = nov,
       volume = {679},
          eid = {L8},
        pages = {L8},
          doi = {10.1051/0004-6361/202347766},
archivePrefix = {arXiv},
       eprint = {2310.17276},
 primaryClass = {astro-ph.SR},
       adsurl = {https://ui.adsabs.harvard.edu/abs/2023A&A...679L...8S}
}

@ARTICLE{Suleimanov2022,
       author = {{Suleimanov}, Valery F. and {Doroshenko}, Victor and {Werner}, Klaus},
        title = "{Hard X-ray luminosity functions of cataclysmic variables: joint Swift/BAT and Gaia data}",
      journal = {\mnras},
         year = 2022,
        month = apr,
       volume = {511},
       number = {4},
        pages = {4937-4945},
          doi = {10.1093/mnras/stac417},
archivePrefix = {arXiv},
       eprint = {2202.05809},
 primaryClass = {astro-ph.HE},
       adsurl = {https://ui.adsabs.harvard.edu/abs/2022MNRAS.511.4937S}
}

@ARTICLE{Rodriguez2025a,
       author = {{Rodriguez}, Antonio C. and {El-Badry}, Kareem and {Suleimanov}, Valery and {Pala}, Anna F. and {Kulkarni}, Shrinivas R. and {Gaensicke}, Boris and {Mori}, Kaya and {Rich}, R. Michael and {Sarkar}, Arnab and {Bao}, Tong and {Lopes de Oliveira}, Raimundo and {Ramsay}, Gavin and {Szkody}, Paula and {Graham}, Matthew and {Prince}, Thomas A. and {Caiazzo}, Ilaria and {Vanderbosch}, Zachary P. and {van Roestel}, Jan and {Das}, Kaustav K. and {Qin}, Yu-Jing and {Kasliwal}, Mansi M. and {Wold}, Avery and {Groom}, Steven L. and {Reiley}, Daniel and {Riddle}, Reed},
        title = "{Cataclysmic Variables and AM CVn Binaries in SRG/eROSITA + Gaia: Volume Limited Samples, X-Ray Luminosity Functions, and Space Densities}",
      journal = {\pasp},
         year = 2025,
        month = jan,
       volume = {137},
       number = {1},
          eid = {014201},
        pages = {014201},
          doi = {10.1088/1538-3873/ada185},
archivePrefix = {arXiv},
       eprint = {2408.16053},
 primaryClass = {astro-ph.HE},
       adsurl = {https://ui.adsabs.harvard.edu/abs/2025PASP..137a4201R}
}

@ARTICLE{Pelisoli2025,
       author = {{Pelisoli}, Ingrid and {Brown}, A.~J. and {Castro Segura}, N. and {Dhillon}, V.~S. and {Dyer}, M.~J. and {Garbutt}, J.~A. and {Green}, M.~J. and {Jarvis}, D. and {Kennedy}, M.~R. and {Kerry}, P. and {Littlefair}, S.~P. and {McCormac}, J. and {Munday}, J. and {Parsons}, S.~G. and {Pike}, E. and {Sahman}, D.~I. and {Yates}, A.},
        title = "{Constraints on an optical counterpart for the long-period radio transient GPM J1839{\ensuremath{-}}10}",
      journal = {\mnras},
         year = 2025,
        month = nov,
       volume = {544},
       number = {1},
        pages = {L76-L82},
          doi = {10.1093/mnrasl/slaf101},
archivePrefix = {arXiv},
       eprint = {2509.20438},
 primaryClass = {astro-ph.SR},
       adsurl = {https://ui.adsabs.harvard.edu/abs/2025MNRAS.544L..76P}
}

@ARTICLE{Wang2025dust,
       author = {{Wang}, Tao and {Yuan}, Haibo and {Chen}, Bingqiu and {Xiang}, Maosheng and {Zhang}, Ruoyi and {Huang}, Bowen and {Gu}, Hongrui and {Wang}, Shuaicong and {Li}, Jiawei},
        title = "{An All-sky 3D Dust Map Based on Gaia and LAMOST}",
      journal = {\apjs},
         year = 2025,
        month = sep,
       volume = {280},
       number = {1},
          eid = {15},
        pages = {15},
          doi = {10.3847/1538-4365/adea39},
archivePrefix = {arXiv},
       eprint = {2509.07640},
 primaryClass = {astro-ph.GA},
       adsurl = {https://ui.adsabs.harvard.edu/abs/2025ApJS..280...15W}
}

@ARTICLE{Lallement2018,
       author = {{Lallement}, R. and {Capitanio}, L. and {Ruiz-Dern}, L. and {Danielski}, C. and {Babusiaux}, C. and {Vergely}, L. and {Elyajouri}, M. and {Arenou}, F. and {Leclerc}, N.},
        title = "{Three-dimensional maps of interstellar dust in the Local Arm: using Gaia, 2MASS, and APOGEE-DR14}",
      journal = {\aap},
         year = 2018,
        month = aug,
       volume = {616},
          eid = {A132},
        pages = {A132},
          doi = {10.1051/0004-6361/201832832},
archivePrefix = {arXiv},
       eprint = {1804.06060},
 primaryClass = {astro-ph.GA},
       adsurl = {https://ui.adsabs.harvard.edu/abs/2018A&A...616A.132L}
}

@ARTICLE{Pelisoli2024,
       author = {{Pelisoli}, Ingrid and {Chomiuk}, Laura and {Strader}, Jay and {Marsh}, T.~R. and {Aydi}, Elias and {Dage}, Kristen C. and {Kyer}, Rebecca and {Molina}, Isabella and {Panurach}, Teresa and {Urquhart}, Ryan and {Maccarone}, Thomas J. and {Rich}, R. Michael and {Rodriguez}, Antonio C. and {Breedt}, E. and {Brown}, A.~J. and {Dhillon}, V.~S. and {Dyer}, M.~J. and {Gaensicke}, Boris T. and {Garbutt}, J.~A. and {Green}, M.~J. and {Kennedy}, M.~R. and {Kerry}, P. and {Littlefair}, S.~P. and {Munday}, James and {Parsons}, S.~G.},
        title = "{A survey for radio emission from white dwarfs in the VLA Sky Survey}",
      journal = {\mnras},
         year = 2024,
        month = jun,
       volume = {531},
       number = {1},
        pages = {1805-1822},
          doi = {10.1093/mnras/stae1275},
archivePrefix = {arXiv},
       eprint = {2402.11015},
 primaryClass = {astro-ph.SR},
       adsurl = {https://ui.adsabs.harvard.edu/abs/2024MNRAS.531.1805P}
}

@ARTICLE{Munday2023,
       author = {{Munday}, James and {Marsh}, T.~R. and {Hollands}, Mark and {Pelisoli}, Ingrid and {Steeghs}, Danny and {Hakala}, Pasi and {Breedt}, Elm{\'e} and {Brown}, Alex and {Dhillon}, V.~S. and {Dyer}, Martin J. and {Green}, Matthew and {Kerry}, Paul and {Littlefair}, S.~P. and {Parsons}, Steven G. and {Sahman}, Dave and {Somjit}, Sorawit and {Sukaum}, Boonchoo and {Wild}, James},
        title = "{Two decades of optical timing of the shortest-period binary star system HM Cancri}",
      journal = {\mnras},
         year = 2023,
        month = feb,
       volume = {518},
       number = {4},
        pages = {5123-5139},
          doi = {10.1093/mnras/stac3385},
archivePrefix = {arXiv},
       eprint = {2211.09834},
 primaryClass = {astro-ph.SR},
       adsurl = {https://ui.adsabs.harvard.edu/abs/2023MNRAS.518.5123M}
}

@ARTICLE{Munday2026,
       author = {{Munday}, James and {Rodriguez}, Antonio C. and {Reindl}, Nicole and {Mackensen}, Nina and {Wong}, Tin Long Sunny and {Littlefair}, S.~P. and {Pelisoli}, Ingrid and {Brown}, Alex and {Castro Segura}, N. and {Chakraborty}, Joheen and {Dawson}, Harry and {Dhillon}, V.~S. and {Dorsch}, Matti and {Dyer}, Martin and {Garbutt}, James A. and {Geier}, Stephan and {Green}, Matthew and {Jarvis}, Dan and {Kennedy}, Mark R. and {Kerry}, Paul and {McCormac}, James and {Parsons}, Steven G. and {van Roestel}, Jan and {Sahman}, Dave and {Tremblay}, P.-E. and {Yates}, Amalie},
        title = "{V407 Vul: a triple star system with an AM CVn detectable by gravitational wave observatories}",
      journal = {arXiv e-prints},
         year = 2026,
        month = jul,
          eid = {arXiv:2607.25557},
        pages = {arXiv:2607.25557},
          doi = {10.48550/arXiv.2607.25557},
archivePrefix = {arXiv},
       eprint = {2607.25557},
 primaryClass = {astro-ph.SR},
       adsurl = {https://ui.adsabs.harvard.edu/abs/2026arXiv260725557M}
}

@ARTICLE{Fitzpatrick2007,
       author = {{Fitzpatrick}, E.~L. and {Massa}, D.},
        title = "{An Analysis of the Shapes of Interstellar Extinction Curves. V. The IR-through-UV Curve Morphology}",
      journal = {\apj},
         year = 2007,
        month = jul,
       volume = {663},
       number = {1},
        pages = {320-341},
          doi = {10.1086/518158},
archivePrefix = {arXiv},
       eprint = {0705.0154},
 primaryClass = {astro-ph},
       adsurl = {https://ui.adsabs.harvard.edu/abs/2007ApJ...663..320F}
}

@ARTICLE{Koester2010,
       author = {{Koester}, D.},
        title = "{White dwarf spectra and atmosphere models}",
      journal = {\memsai},
         year = 2010,
        month = jan,
       volume = {81},
        pages = {921-931},
       adsurl = {https://ui.adsabs.harvard.edu/abs/2010MmSAI..81..921K}
}

@ARTICLE{Hauschildt1999,
       author = {{Hauschildt}, Peter H. and {Allard}, France and {Baron}, E.},
        title = "{The NextGen Model Atmosphere Grid for 3000<=T$_{eff}$<=10,000 K}",
      journal = {\apj},
         year = 1999,
        month = feb,
       volume = {512},
       number = {1},
        pages = {377-385},
          doi = {10.1086/306745},
archivePrefix = {arXiv},
       eprint = {astro-ph/9807286},
 primaryClass = {astro-ph},
       adsurl = {https://ui.adsabs.harvard.edu/abs/1999ApJ...512..377H}
}

@ARTICLE{Ramsay2007,
       author = {{Ramsay}, Gavin and {Brocksopp}, Catherine and {Wu}, Kinwah and {Slee}, Bruce and {Saxton}, Curtis J.},
        title = "{A search for electron cyclotron maser emission from compact binaries}",
      journal = {\mnras},
         year = 2007,
        month = nov,
       volume = {382},
       number = {1},
        pages = {461-465},
          doi = {10.1111/j.1365-2966.2007.12393.x},
archivePrefix = {arXiv},
       eprint = {0709.0264},
 primaryClass = {astro-ph},
       adsurl = {https://ui.adsabs.harvard.edu/abs/2007MNRAS.382..461R}
}

@ARTICLE{Sahu2026,
       author = {{Sahu McCormack}, A. and {Coppejans}, D.~J. and {Kersten}, J. and {Williams}, W. and {Steeghs}, D. and {Ramsay}, G. and {Brunthaler}, A. and {Bright}, J. and {Hajela}, A. and {Castro Segura} N. and {Pelisoli}, I.
       },
        title = "{Constraining the Radio Emission Properties of AM CVns in the Context of Compact White Dwarf Binarie}",
      journal = {submitted to MNRAS},
         year = 2026,
}

@ARTICLE{Maccarone2024,
       author = {{Maccarone}, Thomas J. and {Kupfer}, Thomas and {Najera Casarrubias}, Edgar and {Rivera Sandoval}, Liliana E. and {Shaw}, Aarran W. and {Britt}, Christoper T. and {van Roestel}, Jan and {Zurek}, David R.},
        title = "{Strongly magnetized accretion in two ultracompact binary systems}",
      journal = {\mnras},
         year = 2024,
        month = mar,
       volume = {529},
       number = {1},
        pages = {L28-L32},
          doi = {10.1093/mnrasl/slad194},
archivePrefix = {arXiv},
       eprint = {2302.12318},
 primaryClass = {astro-ph.HE},
       adsurl = {https://ui.adsabs.harvard.edu/abs/2024MNRAS.529L..28M}
}

@ARTICLE{Kalomeni2016,
       author = {{Kalomeni}, B. and {Nelson}, L. and {Rappaport}, S. and {Molnar}, M. and {Quintin}, J. and {Yakut}, K.},
        title = "{Evolution of Cataclysmic Variables and Related Binaries Containing a White Dwarf}",
      journal = {\apj},
         year = 2016,
        month = dec,
       volume = {833},
       number = {1},
          eid = {83},
        pages = {83},
          doi = {10.3847/1538-4357/833/1/83},
archivePrefix = {arXiv},
       eprint = {1610.03051},
 primaryClass = {astro-ph.SR},
       adsurl = {https://ui.adsabs.harvard.edu/abs/2016ApJ...833...83K}
}

@ARTICLE{Wang2Takata026,
       author = {{Wang}, Bingyan and {Takata}, Jumpei},
        title = "{Study for Curvature Radiation and Magnetic Pair-creation Process on Polar-cap Region of Magnetic White Dwarf}",
      journal = {\apj},
         year = 2026,
        month = jul,
       volume = {1006},
       number = {1},
          eid = {38},
        pages = {38},
          doi = {10.3847/1538-4357/ae825c},
archivePrefix = {arXiv},
       eprint = {2606.25806},
 primaryClass = {astro-ph.HE},
       adsurl = {https://ui.adsabs.harvard.edu/abs/2026ApJ..1006...38W}
}

@ARTICLE{OBrien2024,
       author = {{O'Brien}, Mairi W. and {Tremblay}, P.-E. and {Klein}, B.~L. and {Koester}, D. and {Melis}, C. and {B{\'e}dard}, A. and {Cukanovaite}, E. and {Cunningham}, T. and {Doyle}, A.~E. and {G{\"a}nsicke}, B.~T. and {Gentile Fusillo}, N.~P. and {Hollands}, M.~A. and {McCleery}, J. and {Pelisoli}, I. and {Toonen}, S. and {Weinberger}, A.~J. and {Zuckerman}, B.},
        title = "{The 40 pc sample of white dwarfs from Gaia}",
      journal = {\mnras},
         year = 2024,
        month = jan,
       volume = {527},
       number = {3},
        pages = {8687-8705},
          doi = {10.1093/mnras/stad3773},
archivePrefix = {arXiv},
       eprint = {2312.02735},
 primaryClass = {astro-ph.SR},
       adsurl = {https://ui.adsabs.harvard.edu/abs/2024MNRAS.527.8687O}
}

@ARTICLE{Li2026,
       author = {{Li}, Botao and {Jin}, Yongjie and {Qu}, Shike and {Gao}, Chaohua and {Wang}, Wei and {Wang}, Pei and {Jia}, Shumei and {Liu}, Jifeng},
        title = "{A dynamic magneto-ionic environment around a long-period radio transient}",
      journal = {arXiv e-prints},
         year = 2026,
        month = sep,
          eid = {arXiv:2609.23259},
        pages = {arXiv:2609.23259},
archivePrefix = {arXiv},
       eprint = {2609.23259},
 primaryClass = {astro-ph.HE},
       adsurl = {https://ui.adsabs.harvard.edu/abs/2026arXiv260923259L}
}

@ARTICLE{Hermes2017,
       author = {{Hermes}, J.~J. and {G{\"a}nsicke}, B.~T. and {Kawaler}, Steven D. and {Greiss}, S. and {Tremblay}, P.-E. and {Gentile Fusillo}, N.~P. and {Raddi}, R. and {Fanale}, S.~M. and {Bell}, Keaton J. and {Dennihy}, E. and {Fuchs}, J.~T. and {Dunlap}, B.~H. and {Clemens}, J.~C. and {Montgomery}, M.~H. and {Winget}, D.~E. and {Chote}, P. and {Marsh}, T.~R. and {Redfield}, S.},
        title = "{White Dwarf Rotation as a Function of Mass and a Dichotomy of Mode Line Widths: Kepler Observations of 27 Pulsating DA White Dwarfs through K2 Campaign 8}",
      journal = {\apjs},
         year = 2017,
        month = oct,
       volume = {232},
       number = {2},
          eid = {23},
        pages = {23},
          doi = {10.3847/1538-4365/aa8bb5},
archivePrefix = {arXiv},
       eprint = {1709.07004},
 primaryClass = {astro-ph.SR},
       adsurl = {https://ui.adsabs.harvard.edu/abs/2017ApJS..232...23H}
}

@ARTICLE{Kilic2021,
       author = {{Kilic}, Mukremin and {Kosakowski}, Alekzander and {Moss}, Adam G. and {Bergeron}, P. and {Conly}, Annamarie A.},
        title = "{An Isolated White Dwarf with a 70 s Spin Period}",
      journal = {\apjl},
         year = 2021,
        month = dec,
       volume = {923},
       number = {1},
          eid = {L6},
        pages = {L6},
          doi = {10.3847/2041-8213/ac3b60},
archivePrefix = {arXiv},
       eprint = {2111.14902},
 primaryClass = {astro-ph.SR},
       adsurl = {https://ui.adsabs.harvard.edu/abs/2021ApJ...923L...6K}
}

@ARTICLE{2026PASA...43...83P,
       author = {{Pritchard}, Joshua and {Murphy}, Tara and {Dobie}, Dougal and {Lenc}, Emil and {Anumarlapudi}, Akash and {Caleb}, Manisha and {Grainger}, Sophia and {Hurley-Walker}, Natasha and {Kaplan}, David L. and {McSweeney}, Samuel and {Mitchell-Bolton}, Jackson and {Rose}, Kovi and {Sengar}, Rahul and {Wang}, Ziteng and {Willingham}, Jayde and {Zic}, Andrew},
        title = "{Discovery of a 36-min long-period transient ASKAP J142431.2─612611}",
      journal = {\pasa},
         year = 2026,
        month = jun,
       volume = {43},
          eid = {e083},
        pages = {e083},
          doi = {10.1017/pasa.2026.10177},
archivePrefix = {arXiv},
       eprint = {2603.07857},
 primaryClass = {astro-ph.HE},
       adsurl = {https://ui.adsabs.harvard.edu/abs/2026PASA...43...83P}
}

@ARTICLE{2026arXiv260934102H,
       author = {{Hyman}, Scott D. and {Hurley-Walker}, Natasha and {Frail}, Dale A. and {Polisensky}, Emil and {Cotton}, W.~D.},
        title = "{Discovery of a 62-min long-period transient with near-orthogonal rotator geometry}",
      journal = {arXiv e-prints},
         year = 2026,
        month = sep,
          eid = {arXiv:2609.34102},
        pages = {arXiv:2609.34102},
          doi = {10.48550/arXiv.2609.34102},
archivePrefix = {arXiv},
       eprint = {2609.34102},
 primaryClass = {astro-ph.HE},
       adsurl = {https://ui.adsabs.harvard.edu/abs/2026arXiv260934102H}
}

@ARTICLE{Mo2026,
       author = {{Mo}, Geoffrey and {Anumarlapudi}, Akash and {de Ruiter}, Iris and {El-Badry}, Kareem and {Kaplan}, David L. and {Rodriguez}, Antonio C. and {Caiazzo}, Ilaria and {Shin}, Kaitlyn and {Piro}, Anthony L. and {Cunningham}, Tim and {Kelson}, Daniel D.},
        title = "{The long period radio transient ASKAP J1448-68 is a cataclysmic variable}",
      journal = {arXiv e-prints},
         year = 2026,
        month = sep,
          eid = {arXiv:2609.35980},
        pages = {arXiv:2609.35980},
          doi = {10.48550/arXiv.2609.35980},
archivePrefix = {arXiv},
       eprint = {2609.35980},
 primaryClass = {astro-ph.SR},
       adsurl = {https://ui.adsabs.harvard.edu/abs/2026arXiv260935980M}
}

@ARTICLE{Nelson2018,
       author = {{Nelson}, L. and {Schwab}, J. and {Ristic}, M. and {Rappaport}, S.},
        title = "{Minimum Orbital Period of Precataclysmic Variables}",
      journal = {\apj},
         year = 2018,
        month = oct,
       volume = {866},
       number = {2},
          eid = {88},
        pages = {88},
          doi = {10.3847/1538-4357/aae0f9},
archivePrefix = {arXiv},
       eprint = {1808.03423},
 primaryClass = {astro-ph.SR},
       adsurl = {https://ui.adsabs.harvard.edu/abs/2018ApJ...866...88N}
}



\appendix
\section{Evolutionary phase definitions}
\label{extra:defs}

\begin{figure}
	\includegraphics[width=\columnwidth]{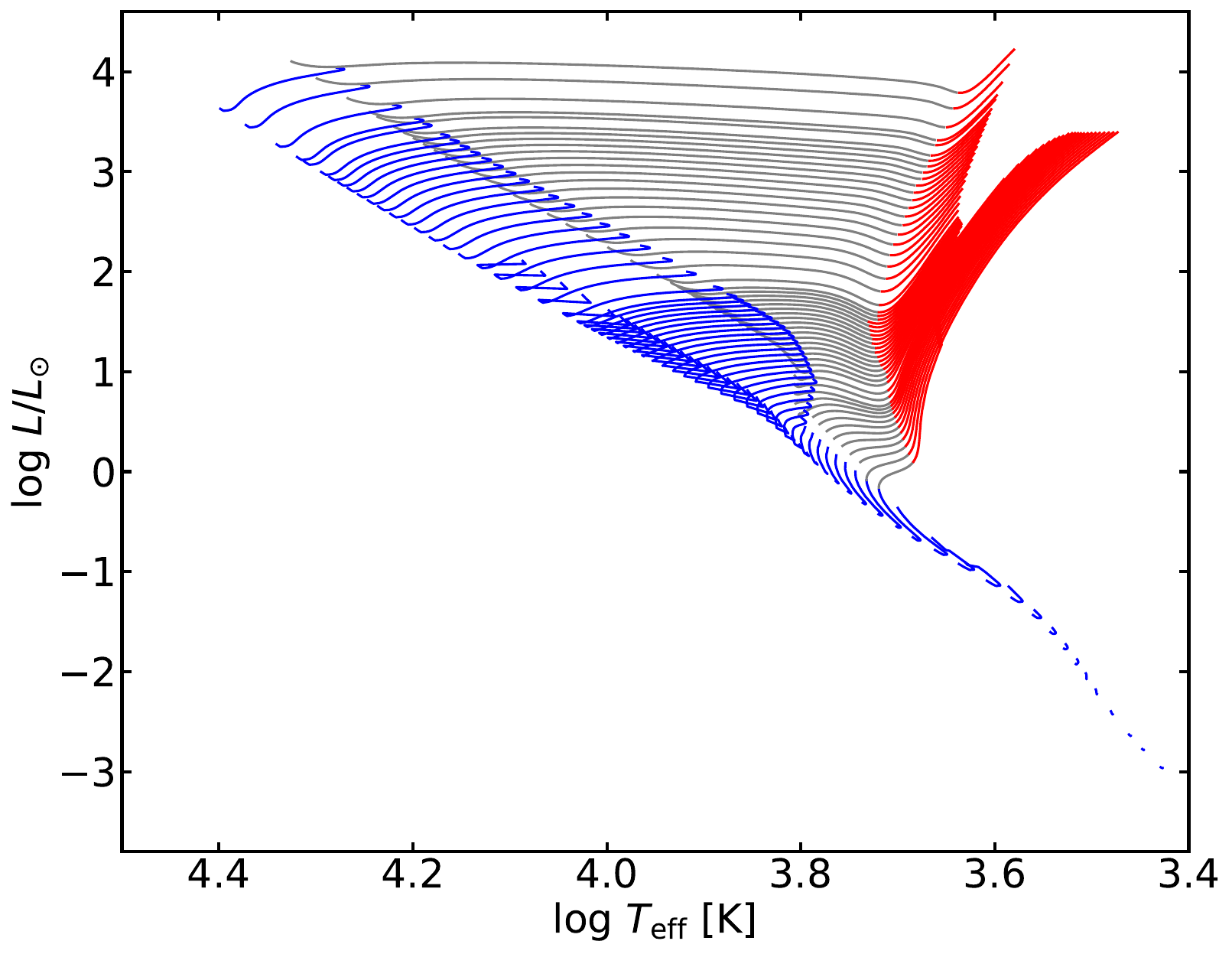}
    \caption{HR-diagram of the PARSEC models of \citet{Bressan2012} used in this work, showing our definition of main sequence in blue, subgiants in grey, and giants in red.}
    \label{fig:hr}
\end{figure}

After testing different conventions and inspecting the resulting HR diagram, our adopted definitions for main sequence, subgiant and giant in the models of \citet{Bressan2012} are:
\begin{itemize}
    \item main sequence: $L_X > 0.99$ and $H_\mathrm{cen} > 10^{-3}$;
    \item subgiant: phase = 7;
    \item giant: phase $\geq$ 8 and  $L_Y > 10^{-3}$,
\end{itemize}
where $L_X$ is the fraction of luminosity from hydrogen burning, $H_\mathrm{cen}$ the central hydrogen mass fraction, phase is a column defined in their models which is related but not directly translating to evolutionary phase (as it also depends on other internal physical process, hence why we do not rely solely on this column), and $L_Y$ is the fraction of luminosity from helium burning. The resulting HR diagram is shown in Figure~\ref{fig:hr}.

\section{Individual notes on all known LPTs}
\label{extra:notes}

\noindent {\bf \lpt{1745}:} with the poorly constrained localisation of \lpt{1745}, there is no identified optical counterpart, but a counterpart cannot be ruled out either. As the distance is also unconstrained, there is only a flux rather than a luminosity constraint in X-rays, an upper limit of $5 \times 10^{-10}$~erg~cm~s$^{-2}$. The flux upper limit of \lpt{1745} is consistent with any white dwarf binary scenario (see Fig.~\ref{fig:xrays}). Its observed radio period is close to the CV period minimum, such that, if it is a white dwarf binary, mass transfer should be happening, though accretion rate would depend on the white dwarf magnetic field.

\noindent {\bf \lpt{1627}:} similar to \lpt{1745}, the poor localisation of \lpt{1627} has prevented the firm identification of an optical counterpart. \citet{Lyman2025} analysed tens of optical sources whose position is consistent with the radio coordinates of \lpt{1627} and effectively ruled out the presence of a white dwarf-main sequence binary based on the lack of radial velocity variability of the stars in the region. They could not rule out an AM~CVn-like binary, which would be below their detection limits. The observed radio period of \lpt{1627}, if orbital, would indeed point at an AM-CVn like binary. The X-ray upper limit only rules out the strongest end of the X-ray luminosity range observed for white dwarf binaries (Fig.~\ref{fig:xrays}), and not the range observed for AM~CVns.

\noindent {\bf \lpt{1839}:} has been proposed to be a white dwarf binary by \citet{Horvath2026a}, with further evidence for this scenario found in \citet{Pelisoli2025}. As shown by the latter, the optical and NIR magnitudes are consistent with a white dwarf binary, given the reddening and distance of \lpt{1839} (see also Figs~\ref{fig:gmag} and \ref{fig:Kmag}). The chance alignment probability with this counterpart is non-negligible at 7 per cent, though detection of variability in the $z_s$ band with a period matching the radio period favours a real association \citep{Pelisoli2025}. The X-ray upper limit does not rule out any binary scenario (Fig.~\ref{fig:xrays}). Given the short spin period of the white dwarf of 21~min, \lpt{1839} would need to have had a previous phase of accretion-driven spin up, as is the case for the known white dwarf pulsars.

\noindent {\bf \lpt{1935}:} \citet{Caleb2024} identified an optical source within 1~arcsec of the radio coordinates, but concluded it to be a foreground unrelated source. Lower magnitude limits were provided in a number of bands (see Table~\ref{tab:lpts}). As \lpt{1935} is very low in the galactic plane ($b = 0.74^{\circ}$), it suffers from considerable and uncertain reddenning: $E(B-V) = 0.62-1.26$ at the estimated distance \citep{Wang2025dust, Lallement2018}. As a result, even the hottest white dwarfs would have $g, r \gtrsim 24$, fainter than the determined magnitude limits (see Fig.~\ref{fig:gmag}). For a main sequence or subgiant star, the magnitude limits exclude any star with $T_\mathrm{eff} \gtrsim 4000$~K (Fig.~\ref{fig:Kmag}). Therefore, at least two possibilities remain for the white dwarf binary scenario: \lpt{1935} could be an AM~CVn binary with a 54~min orbital period, or it could a white dwarf binary where the companion is of type later than K and 54 min is the rotation period of the white dwarf (with an unknown longer orbital period). The relatively low upper limit to the X-ray luminosity places it in a similar range to both AM~CVn binaries and white dwarf pulsars, hence either scenario is possible.

\noindent {\bf \lpt{0704} and \lpt{1101}:} both are confirmed white dwarf binaries where the radio period matches the orbital period \citep{Rodriguez2025, deRuiter2025}. They have been proposed to be pre-CVs \citep{Rodriguez2026}, given the low white dwarf temperature ($T_\mathrm{eff} \lesssim 8000$~K) suggesting no accretion-induced compressional heating, but a very short phase of accretion would still be possible (Schreiber \& Belloni, priv. communication).

\noindent {\bf \lpt{0630}:} has the shortest period of all known LPTs ($\approx 7$~min). The localisation is poor ($\approx 1$~arcmin) which, combined with the low galactic latitude ($b \approx 7^{\circ}$), results in a large number ($\sim$150) of possible optical counterparts \citep{Dong2025a}. With the very short period, \lpt{0630} cannot host a white dwarf-main sequence binary, unless 7~min is the spin period of the white dwarf. The period is, however, typical for an AM~CVn binary. The X-ray upper limit is consistent with either scenario. Similarly, the period derivative of $5.2\pm1.1\times10^{-12}$~s/s is of the same order of magnitude as the observed spin-down for the white dwarf in AR~Sco \citep[e.g.][]{Pelisoli2022} and the orbital period derivative of AM~CVn binaries such as HM~Cnc \citep{Munday2023} or V407~Vul \citep{Munday2026}. It is important to note that \citet{Dong2025a} favour a slowly-spinning neutron star as the underlying source based on two arguments. First, the source shows an abrupt increase in frequency which is consistent with a pulsar glitch. Second, the source shows a rotation measure value that is higher than usual for its inferred distance, suggesting a dense local magneto-ionic environment that would point at a magnetized neutron star. More recently, \citet{Li2026} reported that \lpt{0630} shows extreme rotation measure variability that is hard to reconcile with an isolated star, suggesting the system is a some form of compact binary.

\noindent {\bf \lpt{1832}:} has been proposed to be a white dwarf binary system by \citet{Horvath2026b}, with 44~min being the orbital period and with the system being in a slightly asynchronous state, based on several determinations of rotation measure that would be consistent with a local increase in magnetic field (e.g. a coronal loop) that is fixed in orbital phase. As they outline, such a period would very likely require \lpt{1832} to be an AM~CVn binary. The X-ray luminosity of the system reached relatively high values for an AM~CVn ($7.4\pm3.6 \times 10^{32}$~erg/s, see Table~\ref{tab:lpts}), but would not be an isolated case: SDSS J080449.49$+$161624.8, which has a remarkably similar period to \lpt{1832} of 44.5~min, has been found to have an X-ray luminosity of $\approx 3 \times 10^{32}$~erg~s$^{-1}$ \citep{Maccarone2024}. The proposed explanation is that the white dwarf accretor in SDSS J080449.49$+$161624.8 has a strong magnetic field that suppresses the formation of an accretion disk, leading to accretion along the magnetic lines and driving X-ray emission, akin to intermediate polars which also show stronger X-ray emission than other CV types \citep{Rodriguez2025a}. The same explanation could apply to \lpt{1832}, though we note that the X-ray emission only reached high level of brightness when radio was also at its brightest, with both fluxes being lower outside of the peak activity. As its located in the galactic plane ($b = -0.09^{\circ}$), the lack of an identified optical counterpart is no surprise -- given the distance and reddening even the brightest white dwarfs would have $K_s, J \gtrsim 22$, beyond the magnitude upper limit.

\noindent{\bf \lpt{18395}:} a binary scenario has been disfavoured by \citet{Lee2025} based on the argument that the orbital period should be shorter for binary interactions to power the radio emission; however, as revealed by the discovery of \lpt{0715} and potentially by \lpt{1839}, if the binary scenario of \citet{Horvath2026a} stands, emission is possible at long orbital periods. The upper limit to the X-ray luminosity of \lpt{18395} is consistent with a white dwarf binary (Fig.~\ref{fig:xrays}). The magnitude upper limits are consistent with any white dwarf temperature (Fig.~\ref{fig:gmag}), but rule out a main sequence companion hotter than $\approx 3500$~K (Fig.~\ref{fig:Kmag}). The pulse properties, in particular the occurrence of interpulses, favour an interpretation of the observed period as the spin. Considering these observed properties, \lpt{18395} could be a pre-CV or CV (potentially with an evolved donor).

\noindent{\bf \lpt{1634}:} there is an optical source whose position is consistent with \lpt{1634}, though with a chance alignment probability of 6 per cent. \citet{Dong2025b} favour a neutron star scenario, noting the sizeable chance alignment probability, whereas \citet{Bloot2025} conclude that \lpt{1634} is most likely a white dwarf binary. They constrain the white dwarf temperature to between 15\,000 and 30\,000~K based on the photometric measurements. We find a consistent range of $\approx 12\,000-27\,000$~K (Fig.~\ref{fig:gmag} shows the temperatures for the average reddening of the sample, which is higher than at \lpt{1634}'s location). \citet{Bloot2025} rule out a companion with spectral type earlier than M7 (\lpt{1634} has only a $J$ and no $K_S$ upper limit, and hence it is not included in Fig.~\ref{fig:Kmag}, but we find a stricter upper temperature limit of $\approx 1700$~K, corresponding to spectral type L4). \citet{Dong2025b} highlight the existence of a 4206~s period (5 times the radio period of 841~s), and similarly \citet{Bloot2025} point at a pattern suggesting coupling in a binary system with a 5:2 or 5:3 resonance. Therefore, there is evidence for a binary scenario, and the X-ray limit is consistent with a white dwarf binary system. A final piece of evidence is the occurrence of spin-up: $\dot{P} = -9.03(0.11) \times 10^{-12}$~s~s$^{-1}$, as reported by \citet{Dong2025b}. At the time of discovery, this was used to argue against the white dwarf scenario as the spin-up suggests ongoing mass (and angular momentum) accretion, but the discovery of \lpt{174508} has shown that actively accreting CVs can behave as LPTs. The magnitude of the measured $\dot{P}$ would be high for a $\approx 70$~min orbit (where the system would have aged enough for the white dwarf to progress towards synchronisation with the orbit), but would be consistent if the orbital period is twice as large, for instance. An alternative would be that the short period is the orbit, with a longer rotation period that is being spun up towards synchronisation. Therefore, with current constraints, \lpt{1634} is consistent with a CV where the white dwarf is still experiencing accretion-induced spin up, or an AM~CVn with sub-synchronous rotation.

\noindent{\bf \lpt{1448}:} has been detected from radio to X-rays and is remarkably variable in the optical. Its observed properties are consistent with a magnetic CV \citep{Anumarlapudi2025}, though optical follow-up which confirmed its CV nature \citep{Mo2026} did not identify ionisied helium lines, which are typical of magnetic CVs. The system is potentially a period bouncer, though the nature of the companion is not yet well constrained.

\noindent{\bf \lpt{1755}:} shows intermittent radio pulses with a periodicity of 76~min, slightly lower than the canonical CV orbital period minimum of $\approx 80$~min \citep{McSweeney2025}, though we note that the exact orbital period minimum depends on a range of factors, including metallicity \citep{Kalomeni2016}, meaning a CV cannot be ruled out based on this period alone. It has been proposed to be a slightly asynchronous rotator similar to \lpt{1832} by \citet{McSweeney2025}. The X-ray limit is completely consistent with a white dwarf binary (Fig.~\ref{fig:xrays}). With the low galactic latitude ($b \approx 0.1^{\circ}$) and resulting high reddening, even very hot white dwarfs would not be detectable at \lpt{1755}'s distance (Fig.~\ref{fig:gmag}). A main sequence companion hotter than about 3\,300~K can be ruled out (Fig.~\ref{fig:Kmag}).

\noindent{\bf \lpt{1424}:} discovered by \citet{2026PASA...43...83P}, it showed a 36~min period over an 8-day activity window. No optical counterpart was identified, with some upper limits provided, but the distance to the source is unconstrained and it is near the galactic plane ($b\approx-0.5^{\circ}$), such that the upper limits cannot rule out a binary scenario.

\noindent{\bf \lpt{1651} and \lpt{1700}:} both systems were discovered by \citet{Wang2026}. Other than the period and a relatively shallow $J$-band upper magnitude limit (see Table~\ref{tab:lpts}), there are no other observed constraints to these systems. Considering their low galactic latitude ($b = -0.5$ and $-1.7^{\circ}$, respectively) and uncertain reddening, existing constraints cannot rule out any type of counterpart. The long periods point against an AM~CVn, but other white dwarf binary systems remain possible, although the slow pulse morphology changes observed so far could be an argument in favour of the CV scenario.

\noindent{\bf \lpt{0750}:} has the longest period of any LPT, with tentative periods of $\approx 1$~h and $\approx 14.5$~days, which \citet{Anumarlapudi2026} postulated are the spin an orbital period of a white dwarf binary. With such a long period, interaction with a main sequence companion is highly unlikely, and at the very least a subgiant companion is required (see Section~\ref{sec:theory} and Fig.~\ref{fig:rlof_period}). \lpt{0750} is contaminated by a bright nearby neighbour, especially towards the near-infrared, though limits were provided for some bands by \citet{Anumarlapudi2026}. Taking the $r$ band, even a low-mass subgiant (0.75~M$_{\odot}$) would have been detected given the expected range of reddening values at \lpt{0750}'s direction (Fig.~\ref{fig:j0750}, right). Therefore, if 14.5~days is the orbital period, a near Roche-lobe filling companion can be ruled out. Without confirmation of the observed periods and their origin, the nature of \lpt{0750} remains a puzzle.

\noindent{\bf\lpt{174508}:} is a confirmed interacting white dwarf binary \citep{Rose2026}, postulated to have a substellar companion \citep{Knigge2011}.

\noindent{\bf\lpt{1555}:} published by \citet{2026arXiv260934102H}, it showed a 62.2~min period over a 15.5~h activity window. The distance is unconstrained and no optical counterpart has been identified. Similar to \lpt{18395}, the detection of interpulses suggests that the radio period is the spin rather than the orbit.

\noindent{\bf\lpt{0715}:} was discovered by \citet{McSweeney2026} and shows periods of 7.9~min and 1.3~days, which are interpreted to be the spin of a white dwarf and the orbital period of the binary system. A G-type star counterpart was detected. If this were a main sequence star, it would not be filling its Roche lobe, but a subgiant star would be close to Roche-lobe filling (Fig.~\ref{fig:rlof_mass}), and is consistent with the observed magnitude (Fig.~\ref{fig:j0715}), suggesting the system could be akin to a white dwarf pulsar, but with an evolved companion.


\bsp	
\label{lastpage}
\end{document}